\documentclass[11pt]{article}
\usepackage{mydef2col}
\usepackage{markArticle}

\title{Spectral pricing of Asian options under tiled local volatility}

\shorttitle{Asian options under tiled local volatility}

\author{
\authorstyle{Andrey Itkin\textsuperscript{1}\thanks{e-mail: \url{aitkin@nyu.edu}} \, and
Dmitry Muravey\textsuperscript{2}\thanks{e-mail: \url{d.muravey87@gmail.com}}
}
\newline \newline
\textsuperscript{1}
\institution{FRE Department, Tandon School of Engineering, New York University, USA} \\
\textsuperscript{2}
\institution{Abu Dhabi Investment Authority, UAE}\\
}

\date{\vspace{-2.\baselineskip}\today}

\begin{document}

\maketitle

\lettrineabstract{We develop a spectral method for arithmetic Asian options under local volatility that is piecewise constant in price and time. The Fourier transform of the running integral of the price is propagated across the time intervals on which the volatility is constant, by projecting the transformed equation onto the real eigenbasis of the diffusion operator on each interval. European and double knock-out claims are then evaluated by a cosine expansion on the interval that contains the average. For Bermudan claims, a cosine representation in the running integral gives a backward induction without time stepping between exercise dates. For closely spaced exercise dates, an expansion of the transition kernel on the interval reached by each increment of the running integral, with separate integration across the exercise boundary, improves convergence and permits extrapolation to American exercise. A regularity analysis identifies the boundary and interface contributions to the algebraic convergence of the eigenfunction expansion. Modifying the integrand near barriers that only truncate the price domain removes the boundary contribution. Numerical experiments show substantial accuracy and speed improvements over the tested finite-difference solver for European and barrier claims, and smaller improvements for Bermudan claims.}

{\footnotesize
\vspace{0.2in}
\noindent \textbf{Keywords:} Asian options, local volatility, spectral methods, Galerkin approximation, Fourier-cosine expansion, Bermudan and American options, double barrier options.

\vspace{0.1in}
\noindent \textbf{MSC 2020:} 91G20, 91G60, 65M70, 65T40, 65F60, 60J60, 34L10.
}

%%%%%%%%%%%%%%%%%%%%%%%%%%%%%%%%%%%%%%%%%%%%%%%%%%%%%%%%%%%%%%%%%%%%%%%%%%%%%%%
\section{Introduction} \label{sec:intro}

Asian options pay a function of the average of the underlying price over a period. They are common in commodity, energy and foreign-exchange markets. Averaging reduces the influence of the price on any single date, and it matches the exposure of firms that buy or sell at regular intervals. The average may be arithmetic or geometric and monitored continuously or on discrete dates. It may serve as the underlying of the option, with a fixed strike, or as its strike, with a floating strike. Early-exercise and barrier features are also traded.

For the arithmetic average under geometric Brownian motion no closed form exists, and the literature is large. Approximations match the moments of the average, \cite{TurnbullWakeman1991,Levy1992}. The Laplace transform of the price with respect to maturity was derived in \cite{GemanYor1993}. A change of numeraire reduces the pricing problem to a single spatial dimension, \cite{RogersShi1995,Lipton1999,Vecer2001}. Laguerre expansions, \cite{Dufresne2000}, and a spectral expansion in Whittaker functions, \cite{Linetsky2004}, give series representations of the price. Monte Carlo simulation with the geometric average as a control variate is a standard benchmark, \cite{KemnaVorst1990}. For discrete monitoring, convolution and transform methods exploit the independence of returns, \cite{CarverhillClewlow1990, Benhamou2002, FusaiMeucci2008}. Fourier-cosine expansions price European and early-exercise Asian options under exponential L\'evy models, \cite{ZhangOosterlee2013,ZhangOosterlee2014}, and density projection gives a further transform method for these models, \cite{Kirkby2016}.

Several of these analytical reductions and transform methods exploit the scaling of geometric Brownian motion or independent increments. These properties do not hold under general local volatility, and the price and the average must then be retained as two state variables. The standard tools are partial differential equations in both variables, solved by finite differences or by semi-Lagrangian schemes, \cite{Zvan1998,dHalluin2005}, continuous-time Markov chain approximations of the price, \cite{CaiSongKou2015,CuiLeeLiu2018}, and Monte Carlo simulation. For American Asian options the exercise region lies in the same two-dimensional state space. Dynamic programming on a grid, \cite{BarraquandPudet1996,BenAmeurBretonLEcuyer2002}, two-dimensional Fourier-cosine expansions, \cite{RuijterOosterlee2012}, analytical characterizations of the exercise region, \cite{HansenJorgensen2000, DaiKwok2006}, series expansions based on the early-exercise premium, \cite{DingCuiYang2023}, and regression-based Monte Carlo, \cite{LongstaffSchwartz2001}, have been proposed. Markov chain approximations also treat early exercise under general time-inhomogeneous Markov models, \cite{LiuYangZhang2025}.

For practical use the volatility must also vary with time, at least piecewise. We therefore treat a tiled local volatility, piecewise constant in price and time, the form calibrated in \cite{liptonSepp2011}. Each interval on which the volatility is time independent is called a \emph{time bucket}. Consecutive time buckets are connected by a matrix that re-expands the solution in the eigenbasis of the preceding bucket\footnote{The eigenbasis consists of the eigenfunctions of the spatial operator that satisfy the barrier and interface conditions. Some of them are nonzero at interfaces, and others vanish at every interface. In computations a finite number of them is retained.}.

Such a specification represents the level, the skew and the term structure of volatility directly, and the diffusion operator in each time bucket has an exact real eigenbasis, constructed in \cite{ItkinMuravey2026}. A recent paper prices nonlinear range accruals in this model by propagating the Fourier transform of the occupation time bucket by bucket in these eigenbases, \cite{Itkin2026NRA}. Occupation time and the running integral of the price, which determines the arithmetic average, are both time integrals along the path of a function of the price. For occupation time this integrand is the indicator of a price corridor. For the running integral it is the price itself. The same transform propagation therefore applies to European Asian options, with the corridor indicator replaced by the price.

A similar structure appears in diffusion nuclear magnetic resonance, where the measured signal is the characteristic function of a weighted time integral of a diffusing position, computed in the Laplacian eigenbasis with the matrix of the position operator, \cite{Callaghan1997,Grebenkov2007}. That literature treats time-independent media, mostly with reflecting walls. Here the volatility is layered and changes between buckets, the barriers absorb, and the transform must be turned into option prices.

Early exercise requires the average accumulated up to the exercise date to remain a state variable. We keep the eigenbasis in price and add a cosine basis in the running integral. Each cosine coefficient is a function of price and is propagated by the transform operator at the corresponding frequency. The resulting finite-dimensional system requires no time stepping within a bucket. Price quadrature is used to project the value after exercise, while the exercise decision is imposed by a pointwise maximum. This construction differs from finite-difference discretization of the pricing equation and from integral-equation methods that parametrize the exercise boundary.

When exercise dates are closely spaced, the maximum leaves a kink in the direction of the running integral. The running integral is smoothed indirectly through the price diffusion, but this smoothing is weak over short intervals, and the cosine series converges slowly. A second construction therefore expands the transition kernel of each bucket in cosines on the short interval reached by the increment of the running integral over the bucket, which we call the window of the increment. The value is held on a grid in the running integral, and the exercise boundary is located within its grid cell. A piecewise polynomial approximation of the value is then integrated exactly on each side of the approximate boundary. Refining the exercise dates and extrapolating then approximates American exercise.

The construction requires a bounded price interval. For standard Asian options, artificial absorbing barriers truncate the price domain. For double knock-out Asian options, the barriers are contractual and no domain truncation is needed. Both contracts use the same survival transform, but only artificial barriers permit modification of the integrand near the ends of the domain.

The paper makes three contributions. The main one is a treatment of early exercise. A cosine representation in the running integral gives a Bermudan recursion without time stepping within a bucket. An expansion of the transition kernel of each bucket on the window of the increment, with exact integration across the exercise boundary, extends it to closely spaced exercise dates and, by extrapolation, to American exercise. The second contribution is a regularity analysis of the transformed solution. It locates the points at barriers and volatility interfaces where the solution violates the higher-order compatibility conditions of the diffusion operator. These violations limit the decay of the eigenfunction coefficients to the inverse fifth power of their index. For artificial barriers, flattening the integrand removes the boundary contribution, while the interface contribution remains. The third contribution is the European method itself, obtained from \cite{Itkin2026NRA} by replacing the corridor indicator with the price, together with its extension to a nonzero drift and its acceleration by rational Krylov methods.

Numerical comparisons with closed-form values and a two-dimensional finite-difference (FD) solver assess accuracy and cost. Additional tests diagnose the loss of accuracy of the first Bermudan representation for closely spaced exercise dates and compare cosine inversion with the damped-sinc implementation of \cite{AndersenItkinKazbek2026}.

\Cref{sec:model} sets out the model and contracts. \Cref{sec:transform} derives the transform and its Gaussian special case. \Cref{sec:spectral} describes spectral propagation, stability and regularity. \Cref{sec:european} treats European and barrier claims. \Cref{sec:bermudan} develops the Bermudan recursion, its extension to closely spaced exercise dates and the extrapolation to American exercise. \Cref{sec:extensions} adds a nonzero drift and a rational Krylov approximation of the matrix exponentials. \Cref{sec:numerics} reports the numerical experiments, and \cref{sec:conclusion} concludes. The appendices give an Airy reference calculation, diagnostics of the cosine representation for closely spaced exercise dates and a comparison with damped-sinc inversion.

%%%%%%%%%%%%%%%%%%%%%%%%%%%%%%%%%%%%%%%%%%%%%%%%%%%%%%%%%%%%%%%%%%%%%%%%%%%%%%%
\section{Model and contracts} \label{sec:model}

We use the model of \cite{Itkin2026NRA}. Let $B_- < B_+$ be absorbing barriers and $D = (B_-, B_+)$ the price interval between them, with width $L = B_+ - B_-$ and center $s_c = (B_- + B_+) / 2$. Fixed breakpoints $B_- = Y_0 < Y_1 < \dots < Y_N = B_+$ define $N$ price layers. For a maturity $T > 0$, the partition $0 = t_0 < t_1 < \dots < t_K = T$ defines $K$ time buckets $(t_{k - 1}, t_k]$ of length $\Delta t_k = t_k - t_{k - 1}$. Let $S_t$ denote the underlying price, $S_* \in D$ its initial value and $W_t$ a standard Brownian motion under the pricing measure. We write $\EE$ and $\PP$ for expectation and probability under that measure, with a subscript on $\EE$ for the initial price when needed. The price follows
\begin{equation} \label{eq:sde}
d S_t = \varsigma(t, S_t) \, d W_t, \qquad S_0 = S_*,
\end{equation}
where the local volatility in price units is constant on each tile,
\begin{equation} \label{eq:tiles}
\varsigma(t, s) = \varsigma_{i,k}, \qquad s \in (Y_{i-1}, Y_i), \quad t \in (t_{k - 1}, t_k].
\end{equation}
Constants bound all tile volatilities, $0 < \underline{\varsigma} \le \varsigma_{i,k} \le \overline{\varsigma} < \infty$. The exit time is $\tau = \inf \{ t \ge 0 : S_t \notin D \}$. As in \cite{Itkin2026NRA}, the driftless dynamics describe a spot price with zero cost of carry or a forward price of fixed maturity.

Within bucket $k$ write $\varsigma_k(s) = \varsigma(t, s)$ for $t \in (t_{k - 1}, t_k]$. The generator $G_k f(s) = \frac{1}{2} \varsigma_k^2(s) f''(s)$ acts on functions that vanish at $B_\pm$ and have continuous values and first derivatives at the interior breakpoints. With the speed measure $m_k(ds) = 2 \, ds / \varsigma_k^2(s)$, the operator $G_k$ is self-adjoint in $\mathbb{H}_k = L^2(D, m_k)$, with inner product $\langle \cdot, \cdot \rangle_{\mathbb{H}_k}$. Its eigenpairs $(\mu_n^{(k)}, e_n^{(k)})$, $n = 1, 2, \dots$, satisfy $G_k e_n^{(k)} = -\mu_n^{(k)} e_n^{(k)}$ with $0 < \mu_1^{(k)} < \mu_2^{(k)} < \dots$. The eigenfunctions are orthonormal in $\mathbb{H}_k$ and trigonometric on each layer, \cite{ItkinMuravey2026}.

We call
\begin{equation} \label{eq:average}
I_t = \int_0^t S_u \, du
\end{equation}
the running integral of the price, and $\bar{S}_t = I_t / t$ the arithmetic average at time $t$. On the event $\{ \tau > t \}$ the running integral lies in $(t B_-, t B_+)$ and the average lies in $D$. For a constant discount rate $r$, a strike $K_A$ and a payoff function $h$, a European claim on the average is worth $V[h] = e^{-r T} \, \EE \left[ h(\bar{S}_T) \, \one_{\{ \tau > T \}} \right]$, where $\one_E$ is the indicator of an event $E$. The fixed-strike Asian Call and Put have $h(x) = (x - K_A)^+$ and $h(x) = (K_A - x)^+$. The floating-strike Call pays $(S_T - \bar{S}_T)^+$ on survival. A Bermudan Call can be exercised at the bucket ends $t_1, \dots, t_K$, and exercise at $t_k$ pays $(\bar{S}_{t_k} - K_A)^+$ on survival. An American Call can be exercised at any time $t \in (0, T]$ and pays $(\bar{S}_t - K_A)^+$. The same constructions apply to Bermudan and American Puts after replacing the exercise payoff by $(K_A - I_t / t)^+$, with the continuation operators unchanged.

\begin{myremark} \label{rem:conventions}
For a standard Asian option the barriers are artificial. Consider an unconstrained diffusion that agrees with \eqref{eq:sde} inside $D$. At a real frequency, its transform and the survival transform differ by at most $\PP(\tau \le T)$. A price bound must also account for the payoff. For a nonnegative payoff $h$, the difference between the unconstrained price $V_{\mathrm{free}}[h]$ and the killed price is
\[
V_{\mathrm{free}}[h] - V[h] = e^{-r T} \, \EE \left[h(\bar{S}_T) \, \one_{\{\tau \le T\}}\right].
\]
In particular, the exit probability alone is not a price-error bound for an unbounded Call payoff. For a double knock-out Asian option, the barriers are contractual and the killed price is the required value.
\end{myremark}

%%%%%%%%%%%%%%%%%%%%%%%%%%%%%%%%%%%%%%%%%%%%%%%%%%%%%%%%%%%%%%%%%%%%%%%%%%%%%%%
\section{The transform of the running integral} \label{sec:transform}

The running integral is an additive functional $\int_0^T q(S_t) \, dt$ with the integrand $q(s) = s$. The occupation time of \cite{Itkin2026NRA} has the integrand $q = \one_C$, the indicator of a price corridor $C$. Since $d I_t = S_t \, dt$, the pair $(S_t, I_t)$ is Markovian. Within bucket $k$ its undiscounted backward equation, with $x$ the current value of the running integral, is
\[
u_t + G_k u + s \, u_x = 0.
\]
To compute the Fourier transform of the increment of the running integral over this bucket, consider the terminal condition $u(t_k, s, x) = e^{\iu \xi x} g(s)$ for a real frequency $\xi$ and a bounded terminal function $g$. The coefficients of the equation are independent of $x$, so the solution has the form $u(t, s, x) = e^{\iu \xi x} w(t_k - t, s; \xi)$. Substitution gives
\[
\frac{\partial w}{\partial \vartheta} = G_k w + \iu \xi s \, w, \qquad w(0, s; \xi) = g(s),
\]
where $\vartheta = t_k - t$ is elapsed backward time. The absorbing boundary and spatial interface conditions are those of $G_k$. Thus the Fourier representation replaces the derivative in the running integral by multiplication by $\iu \xi$ and reduces the two-dimensional equation to a family of one-dimensional equations indexed by $\xi$. The same reduction for a general integrand $q(s)$ replaces $\iu \xi s$ by $\iu \xi q(s)$.

The transformed equation contains the multiplication operator $M_X$, defined by $(M_X f)(s) = s \, f(s)$, which is bounded on $\mathbb{H}_k$ because $D$ is bounded. For a real frequency $\xi$ define the bucket propagator
\begin{equation} \label{eq:propagator}
U_k(\xi) = \exp \left\{ \Delta t_k \left( G_k + \iu \xi M_X \right) \right\}
\end{equation}
and the survival transform $\Phi(\xi) = \EE_{S_*} \left[ e^{\iu \xi I_T} \one_{\{ \tau > T \}} \right]$.

\begin{proposition}[Bucket composition] \label{prop:composition}
Under \eqref{eq:sde} and \eqref{eq:tiles}, for every real $\xi$ and every bounded function $g$ on $D$,
\begin{equation} \label{eq:composition}
\left[ U_1(\xi) \, U_2(\xi) \cdots U_K(\xi) \, g \right](S_*) = \EE_{S_*} \left[ e^{\iu \xi I_T} \, g(S_T) \, \one_{\{ \tau > T \}} \right].
\end{equation}
The rightmost operator acts first, and $g \equiv 1$ gives $\Phi(\xi)$.
\end{proposition}

\begin{proof}
Since the tile volatilities are bounded away from zero and infinity, \eqref{eq:sde} has a weak solution unique in law, see Section 5.5 of \cite{KaratzasShreve1991}, and within bucket $k$ the transition semigroup of the process killed at exit is $e^{\vartheta G_k}$ on $\mathbb{H}_k$. The multiplication term $\iu \xi s$ is a bounded perturbation of $G_k$. The Dyson series of the perturbed semigroup, see Chapter 3 of \cite{Pazy1983}, coincides term by term with the expansion of the exponential weight in the Feynman--Kac formula for diffusions killed at exit, \cite{Kac1949}. Hence \eqref{eq:propagator} represents the exponential weight over the bucket and the terminal function. The integral is additive across buckets. Conditioning successively on the price at $t_{K - 1}, \dots, t_1$ and using the Markov property gives \eqref{eq:composition}, exactly as for the occupation time in \cite{Itkin2026NRA}.
\end{proof}

Since $I_T = \int_0^T (S_t - s_c) \, dt + s_c T$, we may replace $M_X$ by $M_X - s_c$ in \eqref{eq:propagator} and multiply the result by $e^{\iu \xi s_c T}$. Multiplication by the centered integrand $s - s_c$ has norm $L / 2$. We use this form throughout.

\begin{myremark} \label{rem:variants}
Several variants change only the frequency or the terminal function in \eqref{eq:composition}. For a real $\omega$, the choice $\xi = -\omega / T$ and $g(s) = e^{\iu \omega s}$ gives $\EE \left[ e^{\iu \omega (S_T - \bar{S}_T)} \one_{\{ \tau > T \}} \right]$, the transform needed for floating strikes. An average over $[t_{k_0}, T]$ only sets $\xi = 0$ in the buckets $k \le k_0$. For a discretely sampled average $J^{-1} \sum_{j=1}^J S_{T_j}$ with fixing dates $T_1 < \dots < T_J$, the transform at a real frequency $\omega$ alternates killed diffusion propagators between fixings with multiplication by $e^{\iu \omega s / J}$ at each fixing. For a spot price with constant cost of carry $\delta$, the forward price $\tilde{S}_t = S_t e^{\delta (T - t)}$ is driftless and $I_T = \int_0^T e^{-\delta (T - t)} \tilde{S}_t \, dt$. The integrand in the forward coordinate, $e^{-\delta (T - t)} s$, then varies within a bucket. Splitting buckets or a Magnus integrator, \cite{Blanes2009}, handles this dependence. This construction assumes a volatility surface tiled in forward coordinates. A surface tiled in spot coordinates instead has moving breakpoints in forward coordinates, and fixed spot barriers also become time dependent.
\end{myremark}

The following special case is exact and serves as a benchmark.

\begin{proposition}[Gaussian values without barriers] \label{prop:gauss}
Let the volatility depend on time only, $\varsigma(t, s) = \varsigma(t)$, and let \eqref{eq:sde} hold on the real line without barriers. Then $\bar{S}_T$ and $S_T - \bar{S}_T$ are Gaussian with means $S_*$ and $0$ and variances
\begin{equation} \label{eq:gaussvar}
v_{\mathrm{fix}} = \frac{1}{T^2} \int_0^T \varsigma^2(t) \, (T - t)^2 \, dt, \qquad v_{\mathrm{flt}} = \frac{1}{T^2} \int_0^T \varsigma^2(t) \, t^2 \, dt.
\end{equation}
\end{proposition}

\begin{proof}
Integration by parts gives $\int_0^T S_t \, dt = T S_* + \int_0^T (T - t) \, d S_t$, and hence $S_T - \bar{S}_T = T^{-1} \int_0^T t \, d S_t$. Both are Wiener integrals of deterministic functions.
\end{proof}

Let $\mathcal{N}$ and $\mathcal{N}'$ denote the standard normal distribution function and density. The fixed-strike Call is then worth $e^{-r T} \left[(S_* - K_A) \, \mathcal{N}(d) + \sqrt{v_{\mathrm{fix}}} \, \mathcal{N}'(d)\right]$ with $d = (S_* - K_A) / \sqrt{v_{\mathrm{fix}}}$. Consider the two-bucket schedules of \cite{Itkin2026NRA}, with $\varsigma_0 = 20$, $T = 1$ and $\varsigma^2(t) / \varsigma_0^2$ equal to $1.6$ and then $0.4$ (high then low, HL) or $0.4$ and then $1.6$ (low then high, LH) on two equal buckets. The ratio $v_{\mathrm{fix}} / \varsigma_0^2$ equals $29/60$ for HL, $11/60$ for LH and $1/3$ for constant volatility, and $v_{\mathrm{flt}}$ exchanges the HL and LH values. Every claim on the terminal price has the same value under the three schedules. With $r = 0$, the at-the-money fixed-strike Call is worth about $5.547$, $3.416$ and $4.607$. Early variance carries the weight $(T - t)^2$, so HL is worth more. This order is the reverse of the one found for accrual Calls in \cite{Itkin2026NRA}.

%%%%%%%%%%%%%%%%%%%%%%%%%%%%%%%%%%%%%%%%%%%%%%%%%%%%%%%%%%%%%%%%%%%%%%%%%%%%%%%
\section{Spectral propagation} \label{sec:spectral}

\subsection{Galerkin propagation and stability} \label{sec:galerkin} \label{sec:dissipation}

We use the eigenfunctions of the diffusion operator $G_k$, rather than those of the full transformed operator $G_k + \iu \xi (M_X - s_c)$. The former are real, orthonormal in $\mathbb{H}_k$ and independent of the Fourier frequency. Retaining the first $M$ of them, we approximate the centered transform within bucket $k$ by
\[
w_M(\vartheta, s; \xi) = \sum_{n=1}^M a_n^{(k)}(\vartheta; \xi) \, e_n^{(k)}(s), \qquad 0 \le \vartheta \le \Delta t_k.
\]
Substituting this expansion into the centered transformed equation and projecting onto $e_m^{(k)}$ in $\mathbb{H}_k$ gives
\[
\frac{d a_m^{(k)}}{d \vartheta} = -\mu_m^{(k)} a_m^{(k)} + \iu \xi \sum_{n=1}^M (X_k)_{mn} \, a_n^{(k)},
\]
where the position matrix is
\begin{equation} \label{eq:X}
(X_k)_{mn} = \int_D (s - s_c) \, e_m^{(k)}(s) \, e_n^{(k)}(s) \, m_k(ds).
\end{equation}
The diffusion part is diagonal, while multiplication by $s - s_c$ couples the coefficients. With $\Lambda_k = \operatorname{diag}(\mu_1^{(k)}, \dots, \mu_M^{(k)})$ and $H_k(\xi) = -\Lambda_k + \iu \xi X_k$, the coefficient vector $a^{(k)}$ satisfies a linear system with constant coefficients. Its solution is
\[
a^{(k)}(\vartheta; \xi) = e^{\vartheta H_k(\xi)} a^{(k)}(0; \xi).
\]
This is the Galerkin propagation within a bucket. No time discretization is required for this finite-dimensional system.

At maturity the terminal function is projected onto the basis of bucket $K$, giving $(\hat{g}_K)_m = \int_D e_m^{(K)} g \, m_K(ds)$. After propagation through bucket $k + 1$, the solution at $t_k$ is represented by $\sum_{n=1}^M (z_{k + 1})_n e_n^{(k + 1)}(s)$, where $z_{k + 1}$ is the coefficient vector at the beginning of that bucket. This function is the terminal condition for bucket $k$. Projecting it onto the basis of bucket $k$ gives $a^{(k)}(0; \xi) = R_k z_{k + 1}$, where
\[
(R_k)_{mn} = \int_D e_m^{(k)}(s) \, e_n^{(k + 1)}(s) \, m_k(ds), \qquad k = 1, \dots, K - 1.
\]
These transfer matrices are those of \cite{Itkin2026NRA}. Thus the solution is propagated backwards through each bucket and re-expanded in the basis of the preceding bucket at each time interface. Writing $z_k(\xi) = a^{(k)}(\Delta t_k; \xi) \in \mathbb{C}^M$, the recursion
\begin{equation} \label{eq:recursion}
z_K = e^{\Delta t_K H_K(\xi)} \hat{g}_K, \qquad z_k = e^{\Delta t_k H_k(\xi)} R_k z_{k + 1}, \quad k = K - 1, \dots, 1,
\end{equation}
approximates \eqref{eq:composition} by $e^{\iu \xi s_c T} \sum_{m=1}^M (z_1)_m \, e_m^{(1)}(S_*)$.

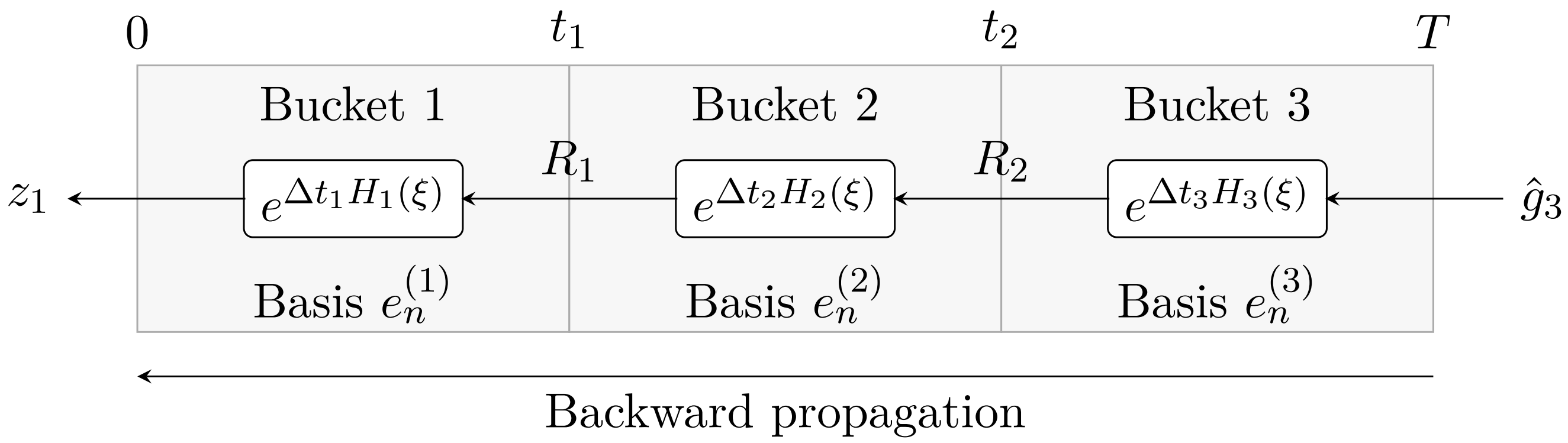
\begin{figure}[!htb]
\centering
\resizebox{\linewidth}{!}{%
\begin{tikzpicture}[x=1cm,y=1cm,>=stealth]
\foreach \j in {1,2,3} {
  \pgfmathsetmacro{\xl}{3.4*(\j-1)}
  \pgfmathsetmacro{\xr}{\xl+3.4}
  \pgfmathsetmacro{\xc}{\xl+1.7}
  \draw[gray!65,fill=gray!6] (\xl,0) rectangle (\xr,2.1);
  \node at (\xc,1.8) {Bucket $\j$};
  \node[draw,rounded corners=2pt,fill=white] at (\xc,1.05) {$e^{\Delta t_{\j} H_{\j}(\xi)}$};
  \node at (\xc,0.3) {Basis $e_n^{(\j)}$};
}
\node[above] at (0,2.1) {$0$};
\node[above] at (3.4,2.1) {$t_1$};
\node[above] at (6.8,2.1) {$t_2$};
\node[above] at (10.2,2.1) {$T$};
\draw[<-] (2.55,1.05) -- node[above] {$R_1$} (4.25,1.05);
\draw[<-] (5.95,1.05) -- node[above] {$R_2$} (7.65,1.05);
\draw[<-] (9.35,1.05) -- (10.75,1.05) node[right] {$\hat{g}_3$};
\draw[->] (0.85,1.05) -- (-0.55,1.05) node[left] {$z_1$};
\draw[->] (10.2,-0.35) -- node[below] {Backward propagation} (0,-0.35);
\end{tikzpicture}%
}
\caption{Backward spectral propagation across three time buckets at a fixed Fourier frequency. Within bucket $k$, the matrix exponential propagates the solution in the eigenbasis of $G_k$. At $t_k$, the transfer matrix $R_k$ re-expands the solution in the basis of bucket $k$. The initial vector for the backward recursion is $\hat{g}_3$.}
\label{fig:bucketpropagation}
\end{figure}

\Cref{fig:bucketpropagation} illustrates the recursion for three buckets. The coefficient vector changes through propagation within a bucket and through projection at its left interface.

The entries of $X_k$ and $R_k$ are integrals of products of trigonometric functions and polynomials on each layer and can be evaluated in closed form. The terminal projection also contains the function $g$. We evaluate them by composite Gauss--Legendre quadrature with panels short enough for the highest retained wavenumber. The exponentials are formed by scaling and squaring, \cite{AlMohyHigham2009}.

\begin{myremark}[Choice of spectral basis]
A direct spectral decomposition of the full transformed operator would lead, on layer $i$, to the equation
\[
\frac{1}{2} \varsigma_{i,k}^2 f'' + \left( \iu \xi (s - s_c) + \lambda \right) f = 0,
\]
where $-\lambda$ is an eigenvalue of that operator. For $\xi \ne 0$ the layer solutions are Airy functions rather than trigonometric functions. The resulting spectral problem is complex and non-self-adjoint, and both its spectrum and the basis used for transfer between buckets would depend on $\xi$. In the Galerkin construction only the diffusion eigenproblem is solved. Its real eigenbasis and the matrices $\Lambda_k$, $X_k$ and $R_k$ can therefore be reused at every Fourier frequency.
\end{myremark}

\Cref{tab:spectralbasiscomparison} summarizes the differences between the two spectral constructions for nonzero real $\xi$. We do not implement the direct Airy spectral construction, and no timing comparison between the two constructions is implied.

\begin{table}[!htb]
\centering
\caption{Comparison of spectral constructions for the Fourier-transformed equation at nonzero real frequency.}
\label{tab:spectralbasiscomparison}
\small
\setlength{\tabcolsep}{3pt}
\begin{tabular}{@{}p{0.27\linewidth}p{0.31\linewidth}p{0.36\linewidth}@{}}
\toprule
Property & Galerkin approach & Direct Airy spectral approach \\
\midrule
Spectral operator & $G_k$ & $G_k + \iu \xi (M_X - s_c)$ \\
Self-adjointness & Self-adjoint & Non-self-adjoint \\
Layerwise eigenfunctions & Sines and cosines & Airy functions \\
Spectrum & Real & Generally complex \\
Basis dependence on $\xi$ & Independent & Dependent \\
Eigenproblem & Once per volatility profile & For each frequency and profile \\
Transfer matrices & Real, frequency-independent & Generally complex, frequency-dependent \\
Time propagation & Matrix exponential & Spectral expansion, when justified \\
\bottomrule
\end{tabular}
\end{table}

\begin{myremark} \label{rem:Xclosed}
For $m \ne n$ the entries of \eqref{eq:X} have the closed form
\begin{equation} \label{eq:Xclosed}
(X_k)_{mn} = \frac{2}{\mu_m^{(k)} - \mu_n^{(k)}} \int_D \frac{d e_m^{(k)}}{d s}(s) \, e_n^{(k)}(s) \, ds.
\end{equation}
It follows from $G_k (s e_m^{(k)}) = \varsigma_k^2 \, e_m^{(k)\prime} + s \, G_k e_m^{(k)}$ and the self-adjointness of $G_k$, because $s e_m^{(k)}$ lies in the domain of $G_k$. In a single layer the off-diagonal entries decay like $m n / (m^2 - n^2)^2$, compared with $1 / |m - n|$ for the corridor matrix of \cite{Itkin2026NRA}. The identity checks the quadrature independently.
\end{myremark}

\begin{proposition}[Dissipation] \label{prop:dissipation}
The matrix $X_k$ is real symmetric with $-\frac{L}{2} \mathrm{Id} \le X_k \le \frac{L}{2} \mathrm{Id}$, where $\mathrm{Id}$ is the identity. For real $\xi$ and $\vartheta \ge 0$, the Euclidean operator norm satisfies
\begin{equation} \label{eq:dissbound}
\left\| e^{\vartheta H_k(\xi)} \right\|_2 \le e^{-\mu_1^{(k)} \vartheta}.
\end{equation}
\end{proposition}

\begin{proof}
For $f = \sum_n z_n e_n^{(k)}$ with $z \in \mathbb{C}^M$ we have $z^* X_k z = \int_D (s - s_c) |f|^2 \, m_k(ds)$, where $z^*$ is the conjugate transpose. This lies between $-\frac{L}{2} z^* z$ and $\frac{L}{2} z^* z$. For real $\xi$ the term $\iu \xi X_k$ is skew-Hermitian, so $\operatorname{Re}(z^* H_k(\xi) z) = -z^* \Lambda_k z \le -\mu_1^{(k)} z^* z$ by the min--max principle. Differentiating the squared norm of a solution of $z' = H_k(\xi) z$ gives \eqref{eq:dissbound}.
\end{proof}

For a complex frequency the same argument gives the bound $e^{(-\mu_1^{(k)} + |\operatorname{Im} \xi| L / 2) \vartheta}$ instead, because the term $\iu \xi X_k$ then has the real symmetric part $-(\operatorname{Im} \xi) X_k$.

The computable residual bound of \cite{Itkin2026NRA} also carries over. Let $P_k$ be the orthogonal projection onto the span of the retained eigenfunctions and $w_M$ the Galerkin solution with coefficient vector $z(\vartheta)$. With the eigenbasis alone $G_k$ maps the trial space into itself, so $w_M$ satisfies the centered transformed equation up to the residual $\iu \xi (\mathrm{Id} - P_k) (M_X - s_c) w_M$. Its squared norm is
\begin{equation} \label{eq:residual}
\left\| (\mathrm{Id} - P_k) (M_X - s_c) w_M \right\|_{\mathbb{H}_k}^2 = z^* \left( X_k^{(2)} - X_k^2 \right) z,
\end{equation}
where $X_k^{(2)}$ is the Galerkin matrix of multiplication by $(s - s_c)^2$. The right side does not depend on $s_c$. It replaces the expression $z^* (\mathcal{C}_k - \mathcal{C}_k^2) z$ of \cite{Itkin2026NRA}, where $\mathcal{C}_k$ is the Galerkin matrix of the corridor indicator and the identity rests on the idempotence of the indicator. For real $\xi$ the semigroup generated by $G_k + \iu \xi (M_X - s_c)$ is a contraction on $\mathbb{H}_k$, since $G_k$ is dissipative and the multiplication term is skew-adjoint. Let $w$ be the exact centered solution with the same initial function. The error $w - w_M$ solves the centered transformed equation forced by the residual, and therefore
\begin{equation} \label{eq:residualbound}
\left\| w(\vartheta) - w_M(\vartheta) \right\|_{\mathbb{H}_k} \le \left\| (\mathrm{Id} - P_k) w(0) \right\|_{\mathbb{H}_k} + |\xi| \int_0^\vartheta \left( z^*(\sigma) \left( X_k^{(2)} - X_k^2 \right) z(\sigma) \right)^{1/2} d\sigma.
\end{equation}
We have not evaluated this bound in the tests.

\subsection{Regularity and boundary modification} \label{sec:regularity} \label{sec:flat}

\begin{proposition}[Regularity of the transformed solution] \label{prop:regularity}
Fix bucket $k$, a terminal function $g \in \mathbb{H}_k$ and an elapsed time $\vartheta > 0$. Let $w = e^{\vartheta (G_k + \iu \xi M_X)} g$ and write $[\cdot]$ for the jump across an interior breakpoint in the direction of increasing price. Then $w$ and $G_k w$ lie in the domain of $G_k$, the derivative of $G_k^2 w$ is continuous at the interior breakpoints, and
\begin{equation} \label{eq:jumps}
\left[ G_k^2 w \right](Y_i) = -\iu \xi \left[ \varsigma_k^2 \right](Y_i) \, w'(Y_i), \qquad G_k^2 w(B_\pm) = -\iu \xi \, \varsigma_k^2(B_\pm) \, w'(B_\pm),
\end{equation}
where $\varsigma_k^2(B_\pm)$ is the value in the adjacent layer. Consequently
\begin{equation} \label{eq:decay}
\langle w, e_n^{(k)} \rangle_{\mathbb{H}_k} = \left( \mu_n^{(k)} \right)^{-2} \langle G_k^2 w, e_n^{(k)} \rangle_{\mathbb{H}_k} = O(n^{-5}).
\end{equation}
The leading boundary and interface terms are of order $n^{-5}$ and may cancel for particular indices.
\end{proposition}

\begin{proof}
Let $A = G_k + \iu \xi M_X$. Since $M_X$ is bounded, $A$ generates an analytic semigroup on the domain of $G_k$, and $w$ lies in the domain of every power of $A$. In particular $A w$ and $A^2 w$ vanish at $B_\pm$ and have continuous values and first derivatives. The function $s w$ has the same properties as $w$, so $G_k w = A w - \iu \xi s w$ lies in the domain of $G_k$. On each layer $G_k (s w) = \varsigma_k^2 w' + s \, G_k w$, hence
\[
G_k^2 w = A^2 w - \iu \xi s \, A w - \iu \xi s \, G_k w - \iu \xi \varsigma_k^2 w'.
\]
The first three terms are continuous, have continuous derivatives and vanish at $B_\pm$. The last term jumps with $\varsigma_k^2$ because $w'$ is continuous, which gives \eqref{eq:jumps}. Its derivative $\varsigma_k^2 w'' = 2 \, G_k w$ is continuous. For \eqref{eq:decay}, $\langle f, e_n^{(k)} \rangle_{\mathbb{H}_k} = -(\mu_n^{(k)})^{-1} \langle G_k f, e_n^{(k)} \rangle_{\mathbb{H}_k}$ for $f$ in the domain of $G_k$, applied to $w$ and to $G_k w$. For the piecewise smooth function $G_k^2 w$, two integrations by parts on each layer leave boundary and jump terms proportional to values of $e_n^{(k)\prime}$, which are $O(n)$, multiplied by $(\mu_n^{(k)})^{-1} = O(n^{-2})$.
\end{proof}

We call the right sides of \eqref{eq:jumps} the compatibility defects of $w$. They measure the failure of $G_k^2 w$ to satisfy the interface and boundary conditions of the domain of $G_k$. For the occupation transform the analogous defect appears already in $G_k w$, at the corridor edges, and the coefficients decay like $n^{-3}$, \cite{Itkin2026NRA}. The indicator produces no defect at volatility interfaces, because it is locally constant there. The integrand $q(s) = s$ instead produces a defect at every interface where the volatility jumps and at both barriers. The auxiliary functions that \cite{Itkin2026NRA} introduces to resolve the jumps of the corridor indicator are not needed, since this integrand has no jumps.

The defect at a barrier comes from the slope of the integrand there. For standard Asian options the integrand near the artificial barriers can be modified at the cost of a truncation error comparable to the one already accepted.

\begin{proposition}[Flattened integrand] \label{prop:flat}
Let $\ell > 0$ and $\beta > 0$ with $\ell + \beta \le L / 2$. Let $q_\ell$ be an infinitely differentiable odd function with $q_\ell(y) = y$ for $|y| \le \ell$ and $0 \le q_\ell'(y) \le 1$, whose derivatives of every positive order vanish for $|y| \ge \ell + \beta$. Replace $M_X - s_c$ by multiplication by $q_\ell(s - s_c)$. Then for real $\xi$ the survival transform changes by at most $2 \, \PP \left( \sup_{t \le T} |S_t - s_c| > \ell \right)$. In a single layer the compatibility defects at the barriers in \eqref{eq:jumps} vanish, and the eigenfunction coefficients of the transformed solution decay faster than any power of $n$.
\end{proposition}

\begin{proof}
The two exponential weights coincide on paths that stay in $[s_c - \ell, s_c + \ell]$, and both have modulus one for real $\xi$. Let $A = G_k + \iu \xi q_\ell(s - s_c)$. All derivatives of positive order of $q_\ell$ vanish at the barriers. The product rule then shows that $G_k^j w$ at $B_\pm$ is a linear combination of the values of $A^m w$ at $B_\pm$, $m \le j$, all of which vanish. In a single layer every $G_k^j w$ is smooth in the interior, so it lies in the domain of $G_k$, and $\langle w, e_n \rangle_{\mathbb{H}_k} = (-\mu_n)^{-j} \langle G_k^j w, e_n \rangle_{\mathbb{H}_k}$ for every $j$.
\end{proof}

For a Lipschitz payoff with constant $L_h$, the change in the killed European price caused by flattening is bounded by
\begin{equation} \label{eq:flatpricebound}
\frac{e^{-r T} L_h}{T} \int_0^T \EE \left[\left(|S_t - s_c| - \ell \right)^+\right] dt.
\end{equation}
Indeed, $|y - q_\ell(y)| \le (|y| - \ell)^+$, and integration along each path bounds the change in its average. The expectation in \eqref{eq:flatpricebound} may be taken under the unconstrained diffusion. For a contractual barrier the integrand must equal the price up to the barrier, so the defect there is retained. The defects at volatility interfaces remain in either case.

\section{European and barrier claims} \label{sec:european} \label{sec:barrier}

On survival the average lies in $D$. Its law is a subprobability measure with total mass $\PP(\tau > T)$ and no point masses. We expect its density to vanish to high order at both ends of $D$, because an average close to a barrier requires the path to stay close to that barrier for most of the period. We do not prove this. Write $\psi(\omega) = \Phi(\omega / T)$ for the transform of $\bar{S}_T$ on survival. The normalized average $(\bar{S}_T - B_-) / L$ has the cosine moments
\begin{equation} \label{eq:etan}
\eta_n = \operatorname{Re} \left[ e^{-\iu n \pi B_- / L} \, \psi \left( \frac{n \pi}{L} \right) \right], \qquad n \ge 0.
\end{equation}
Only real parts at the harmonic frequencies are needed, because the support is exact. For an integer cutoff $F$ and a payoff $h$ the price is approximated by
\begin{equation} \label{eq:cosprice}
V_F[h] = e^{-r T} \left[ \eta_0 \mathcal{H}_0 + 2 \sum_{n=1}^F \eta_n \mathcal{H}_n \right], \qquad \mathcal{H}_n = \int_0^1 h(B_- + L x) \cos(n \pi x) \, dx,
\end{equation}
\cite{FangOosterlee2008}. For the Call with $\kappa = (K_A - B_-) / L \in (0, 1)$,
\begin{equation} \label{eq:coscall}
\mathcal{H}_0 = \frac{L}{2} (1 - \kappa)^2, \qquad \mathcal{H}_n = L \, \frac{(-1)^n - \cos(n \pi \kappa)}{(n \pi)^2}, \quad n \ge 1.
\end{equation}
For the Put, $\mathcal{H}_0 = \frac{L}{2} \kappa^2$ and $\mathcal{H}_n = L \left( 1 - \cos(n \pi \kappa) \right) / (n \pi)^2$. The floating-strike Call uses the same formulas with the transform of $S_T - \bar{S}_T$, the support $(-L, L)$ in place of $D$ and the strike zero, that is, with $B_-$ replaced by $-L$, $L$ by $2 L$ and $\kappa$ by $1/2$.

There are no endpoint masses and no endpoint singularities to fit, so the cosine moments decay at a rate set by the smoothness and spread of the density. The payoff coefficients carry the factor $L$, however. Errors of the transform at the harmonic frequencies are therefore multiplied by the width of the support, and a support much wider than the spread of the average needs a correspondingly large $F$.

%%%%%%%%%%%%%%%%%%%%%%%%%%%%%%%%%%%%%%%%%%%%%%%%%%%%%%%%%%%%%%%%%%%%%%%%%%%%%%%
A double knock-out Asian option pays nothing if the price leaves $D$ before maturity. Its barriers are contractual, and the survival transform of \cref{prop:composition} represents the claim exactly, without truncation of the price domain. The cosine expansion \eqref{eq:cosprice} applies unchanged, and so does the floating-strike transform of \cref{rem:variants}. The term with $n = 0$ in \eqref{eq:cosprice} carries the survival probability $\eta_0 = \PP(\tau > T)$, which is reproduced exactly up to the spatial error of the transform.

Three features distinguish barrier contracts from standard ones. First, the integrand cannot be flattened near the barriers, because the payoff depends on the path up to the barriers. The compatibility defects of \cref{prop:regularity} at the barriers are part of the problem, and the eigenfunction coefficients decay like $n^{-5}$. Second, the transform of the average decays much more slowly than in the barrier-free case. Surviving paths are confined to $D$, and the law of the average on survival is far from Gaussian. More cosine terms are therefore needed, and the cutoff $F$ must be chosen from the measured decay of the transform. Third, the barriers usually make the price domain narrow relative to the volatility, which favors the eigenfunction expansion, since few eigenfunctions resolve a narrow domain.

With contractual barriers the transform computed by \eqref{eq:recursion} is the exact object to be priced, and every error is a spatial or inversion error. With artificial barriers the same computation prices a double knock-out contract, and the truncation error of \cref{rem:conventions} must be added.

%%%%%%%%%%%%%%%%%%%%%%%%%%%%%%%%%%%%%%%%%%%%%%%%%%%%%%%%%%%%%%%%%%%%%%%%%%%%%%%
\section{Bermudan claims} \label{sec:bermudan}

Exercise of the Bermudan Call at $t_k$ pays $(I_{t_k} / t_k - K_A)^+$. The exercise decision therefore depends on the running integral accumulated up to that date, and not only on the current price. Since $d I_t = S_t \, dt$, the pair $(S_t, I_t)$ is a Markov process. Let $V_k(s, x)$ denote the value at $t_k$ of the surviving claim with $S_{t_k} = s$ and $I_{t_k} = x$, after the exercise decision at $t_k$. Dynamic programming gives $V_K(s, x) = (x / T - K_A)^+$ and
\begin{equation} \label{eq:dynprog}
V_{k - 1}(s, x) = \max \left\{ C_{k - 1}(s, x), \, (x / t_{k - 1} - K_A)^+ \right\}, \qquad k = K, \dots, 2,
\end{equation}
where the continuation value is
\begin{equation} \label{eq:continuation}
C_{k - 1}(s, x) = e^{-r \Delta t_k} \, \EE \left[ V_k \left( S_{t_k}, x + \Delta I_k \right) \one_{\{ \tau > t_k \}} \, \middle| \, S_{t_{k - 1}} = s, \ \tau > t_{k - 1} \right]
\end{equation}
and $\Delta I_k = \int_{t_{k - 1}}^{t_k} S_u \, du$ is the increment of the running integral over bucket $k$. The price of the claim is $C_0(S_*, 0)$.

Between exercise dates, \eqref{eq:continuation} accounts jointly for the terminal price and the increment of its running integral. These quantities are dependent because the integral is taken along the same price path. The transform operator represents this joint evolution, and a cosine expansion permits its application to the continuation value.

On survival the running integral at $t_k$ lies in the reachable interval $\mathcal{I}_k = [t_k B_-, t_k B_+]$, of length $L_k = t_k L$. We expand $V_k$ in $x$ on this interval,
\begin{equation} \label{eq:bermrep}
V_k(s, x) = \sideset{}{'}\sum_{n \ge 0} v_{k,n}(s) \cos \left( \omega_{k,n} (x - t_k B_-) \right), \qquad \omega_{k,n} = \frac{n \pi}{L_k},
\end{equation}
where the prime halves the term with $n = 0$. The coefficients
\begin{equation} \label{eq:bermcoef}
v_{k,n}(s) = \frac{2}{L_k} \int_{\mathcal{I}_k} V_k(s, x) \cos \left( \omega_{k,n} (x - t_k B_-) \right) dx
\end{equation}
are real functions of price. The cosine basis suits this problem for two reasons. It is complete on the bounded reachable interval, so the running integral needs no truncation. A shift of $x$ changes only the phase of each mode, which is exactly what the transform propagator can carry.

\begin{proposition}[Continuation in cosine form] \label{prop:continuation}
Let $V_k$ be bounded on $D \times \mathcal{I}_k$, and let $V_k(s, \cdot)$ be continuous and piecewise continuously differentiable on $\mathcal{I}_k$, with a derivative bounded uniformly in $s$. Then for $x \in \mathcal{I}_{k - 1}$ and $s \in D$,
\begin{equation} \label{eq:bermprop}
C_{k - 1}(s, x) = e^{-r \Delta t_k} \sideset{}{'}\sum_{n \ge 0} \operatorname{Re} \left\{ e^{\iu \omega_{k,n} (x - t_k B_-)} \left[ U_k(\omega_{k,n}) \, v_{k,n} \right](s) \right\}.
\end{equation}
\end{proposition}

\begin{proof}
If $x \in \mathcal{I}_{k - 1}$ and the path survives the bucket, then $x + \Delta I_k \in \mathcal{I}_k$, so \eqref{eq:bermrep} applies without periodic extension. Under the assumptions the even extension of $V_k(s, \cdot)$ is continuous and piecewise continuously differentiable, so the series converges uniformly in $s$ and $x$, and the sum and the expectation may be exchanged. Since $v_{k,n}$ is real, each term of \eqref{eq:continuation} equals the real part of $e^{\iu \omega_{k,n} (x - t_k B_-)} \EE[ v_{k,n}(S_{t_k}) e^{\iu \omega_{k,n} \Delta I_k} \allowbreak \one_{\{ \tau > t_k \}} ]$. \Cref{prop:composition}, applied to one bucket with $g = v_{k,n}$ and $\xi = \omega_{k,n}$, identifies this expectation with $[U_k(\omega_{k,n}) v_{k,n}](s)$.
\end{proof}

Each mode is propagated independently of the others. The coefficient function $v_{k,n}$, a function of price, is mapped by the bucket propagator at the frequency $\omega_{k,n}$ of the mode. This single operator accounts for the diffusion of the price, the killing at the barriers and the accumulation of the running integral during the bucket. The starting value $x$ of the running integral enters only through the phase factor. In the Galerkin basis of \cref{sec:galerkin} the propagation of one mode costs one matrix exponential $e^{\Delta t_k H_k(\omega_{k,n})}$ of size $M$, applied to the coefficient vector of $v_{k,n}$. The frequencies $\omega_{k,n}$ depend on the date through $L_k$, so the exponentials differ between buckets even when the volatilities coincide.

\subsection{Implementation and convergence} \label{sec:algorithm} \label{sec:cost} \label{sec:relation}

The value at each exercise date is stored on a tensor grid, formed by the price quadrature nodes of \cref{sec:galerkin} and the midpoints of $n_x$ equal cells of $\mathcal{I}_k$. One backward step from $t_k$ to $t_{k - 1}$ consists of five operations. First, a discrete cosine transform in $x$ of the stored values gives the coefficients $v_{k,n}$, $0 \le n \le F$, at every price node. This is the midpoint rule for \eqref{eq:bermcoef}. Second, each coefficient function is projected onto the eigenfunctions of bucket $k$ by the quadrature of \cref{sec:galerkin}. Third, each projected vector is multiplied by $e^{\Delta t_k H_k(\omega_{k,n})}$ and by the phase $e^{\iu \omega_{k,n} s_c \Delta t_k}$ of the centering. Fourth, the propagated vectors are evaluated at the price nodes, and the sum \eqref{eq:bermprop} is formed at the midpoints of $\mathcal{I}_{k - 1}$. Fifth, the maximum \eqref{eq:dynprog} with the exercise value gives the stored values of $V_{k - 1}$. At the last step, $k = 1$, the sum is evaluated at $s = S_*$ and $x = 0$, which gives the price.

A backward step requires $F + 1$ matrix exponentials of size $M$, one discrete cosine transform of the stored values, and matrix products for projection and reconstruction. The reconstruction uses the frequencies of $\mathcal{I}_k$ at points of the shorter interval $\mathcal{I}_{k - 1}$, so it is not an ordinary inverse discrete cosine transform. At fixed $M$, $F$, $n_x$ and price quadrature, the work is proportional to the number of exercise dates. No time discretization is used within a bucket.

The maximum in \eqref{eq:dynprog} generally creates derivative jumps along the exercise boundary. An interior kink in price contributes eigenfunction coefficients of order $n^{-2}$. There is also a defect at the barriers. At an exercise date and a fixed $x$ with positive exercise value, $V_k(s, x)$ approaches $(x / t_k - K_A)^+$ as $s$ approaches either barrier from inside $D$, whereas the Dirichlet eigenfunctions vanish there. In the constant-volatility case this defect produces an $n^{-1}$ sine-coefficient tail. Both effects slow the convergence of the projected exercise value. Between dates the diffusion smooths this value, with the diffusion eigenfunctions damped by $e^{-\mu_n^{(k)} \Delta t_k}$. Shorter intervals provide less smoothing. Price quadrature must also resolve the projected value, and the midpoint rule for its cosine coefficients has second-order accuracy in $1 / n_x$ when the value is piecewise smooth with derivative jumps.

The recursion extends the use of cosine expansions for early-exercise options in \cite{FangOosterlee2009,ZhangOosterlee2014} to tiled local volatility. The price remains a state variable, and its eigenbasis represents the dependence between the price and the running integral. The exercise boundary is not parametrized. It enters through the maximum at the quadrature nodes.

%%%%%%%%%%%%%%%%%%%%%%%%%%%%%%%%%%%%%%%%%%%%%%%%%%%%%%%%%%%%%%%%%%%%%%%%%%%%%%%

\begin{myremark}[Closely spaced exercise dates] \label{rem:spacing}
Nested exercise sets give nondecreasing exact Bermudan values. The finite spectral approximation need not preserve this ordering. Let $N_{\mathrm{ex}}$ be the number of equally spaced exercise dates. Since $\mu_M^{(k)}$ is of order $M^2$, keeping the diffusion damping at the truncation index fixed as $\Delta t = T / N_{\mathrm{ex}}$ decreases suggests $M$ proportional to $N_{\mathrm{ex}}^{1/2}$. This is a resolution criterion, not an error estimate for the complete recursion. With fixed $F$ and dense matrix exponentials it gives a conditional cost estimate of order $N_{\mathrm{ex}}^{5/2}$.

A second limitation concerns the running integral. In the constant-volatility tests, the exercise boundary lies next to the line $x = K_A t_k$ for prices well below the strike, so the maximum in \eqref{eq:dynprog} creates a kink in $x$ there. The running integral has no diffusion of its own. Without barriers and under constant volatility, a cosine mode of frequency $\omega$ that does not depend on price is damped over one bucket only by the factor $\exp(-\omega^2 \varsigma^2 \Delta t_k^3 / 6)$, where $\varsigma^2 \Delta t_k^3 / 3$ is the variance of $\Delta I_k$ given the price at $t_{k - 1}$. For closely spaced dates this factor is close to one at the frequencies that resolve the kink. The truncation of \eqref{eq:bermrep} then leaves oscillations near the kink, which the maximum clips at every date.
\end{myremark}

\subsection{Expansion on the window of the increment} \label{sec:window}

On survival the increment $\Delta I_k$ lies in the window $\mathcal{J}_k = [B_- \Delta t_k, B_+ \Delta t_k]$, of length $L \Delta t_k$. For $x \in \mathcal{I}_{k - 1}$ the shifted window $x + \mathcal{J}_k$ lies in $\mathcal{I}_k$. Instead of one cosine series on $\mathcal{I}_k$, we expand, for each $x$, the restriction of the value to the shifted window. With the window frequencies
\begin{equation} \label{eq:windowfreq}
\nu_{k,n} = \frac{n \pi}{L \Delta t_k}, \qquad n \ge 0,
\end{equation}
define the window coefficients
\begin{equation} \label{eq:windowcoef}
W_{k,n}(s, x) = \int_{\mathcal{J}_k} V_k(s, x + y) \cos \left( \nu_{k,n} (y - B_- \Delta t_k) \right) dy.
\end{equation}

\begin{proposition}[Continuation on the window] \label{prop:window}
Let $V_k$ satisfy the assumptions of \cref{prop:continuation}. Then for $x \in \mathcal{I}_{k - 1}$ and $s \in D$,
\begin{equation} \label{eq:windowcont}
C_{k - 1}(s, x) = \frac{2 e^{-r \Delta t_k}}{L \Delta t_k} \sideset{}{'}\sum_{n \ge 0} \operatorname{Re} \left\{ e^{-\iu \nu_{k,n} B_- \Delta t_k} \left[ U_k(\nu_{k,n}) \, W_{k,n}(\cdot, x) \right](s) \right\}.
\end{equation}
\end{proposition}

\begin{proof}
For fixed $s'$ and $x$, the function $y \mapsto V_k(s', x + y)$ is continuous and piecewise continuously differentiable on $\mathcal{J}_k$, and so is its even periodic extension. Its cosine series on $\mathcal{J}_k$, with coefficients $2 W_{k,n}(s', x) / (L \Delta t_k)$, therefore converges uniformly. The bound on the derivative makes the convergence uniform in $s'$ as well. Insert the series with $s' = S_{t_k}$ and $y = \Delta I_k$ into \eqref{eq:continuation}, and exchange the sum and the expectation. Since $W_{k,n}$ is real, each term equals the real part of $e^{-\iu \nu_{k,n} B_- \Delta t_k} \EE [ W_{k,n}(S_{t_k}, x) \, e^{\iu \nu_{k,n} \Delta I_k} \one_{\{ \tau > t_k \}} ]$, with the conditioning of \eqref{eq:continuation}. \Cref{prop:composition}, applied to one bucket, identifies this expectation with $[U_k(\nu_{k,n}) W_{k,n}(\cdot, x)](s)$.
\end{proof}

\Cref{prop:window} exchanges the roles of the two expansions in \cref{prop:continuation}. There the value is expanded once on the whole interval $\mathcal{I}_k$, and the truncated series must resolve the kink at the exercise boundary. In \eqref{eq:windowcont} the convergence comes from the propagators. Under constant volatility without barriers, the increment $\Delta I_k$ given the prices at both ends of the bucket is Gaussian with variance $\varsigma^2 \Delta t_k^3 / 12$, the variance of the integral of a Brownian bridge. The terms of \eqref{eq:windowcont} therefore decay like $\exp(-\nu_{k,n}^2 \varsigma^2 \Delta t_k^3 / 24)$, whatever the smoothness of $V_k$, up to the effect of the barriers on this conditional law.

Let $F_{\mathrm{w}}$ be the largest retained index in \eqref{eq:windowcont}. For a fixed accuracy, $F_{\mathrm{w}}$ grows like $L / (\varsigma \Delta t_k^{1/2})$. The frequencies \eqref{eq:windowfreq} depend on the length of the bucket but not on the date. For buckets of equal length and equal volatilities the operators $U_k(\nu_{k,n})$ coincide and are computed once.

For the discretization we take buckets of equal length $\Delta t$. Let $n_{\mathrm{w}}$ be a positive integer and $\Delta x = L \Delta t / n_{\mathrm{w}}$. The value at $t_k$ is stored at the price quadrature nodes of \cref{sec:galerkin} and at the nodes $x_{k,j} = t_k B_- + j \, \Delta x$, $j = 0, \dots, k n_{\mathrm{w}}$, of a uniform grid on $\mathcal{I}_k$. The window shifted to $x_{k - 1, j}$ starts at the node $x_{k, j}$ of the later grid and contains $n_{\mathrm{w}}$ cells.

Between the nodes, $V_k(s, \cdot)$ is interpolated by the cubic polynomial through the four nearest nodes. Inserting the interpolant into \eqref{eq:windowcoef} gives $W_{k,n}(s, x_{k - 1, j}) = \sum_l w_{n,l} V_k(s, x_{k, j + l})$. Here $w_{n,l}$ is the integral of the cosine in \eqref{eq:windowcoef} against the cardinal function of the interpolant at the node $l$ of the window, $l = -1, \dots, n_{\mathrm{w}} + 1$. The weights do not depend on $j$ or $k$, and Gauss--Legendre quadrature computes them to machine precision. Then \eqref{eq:windowcont} becomes the discrete convolution\footnote{The closest relative of the window convolution is the FFT-based convolution method for early exercise of \cite{Lord2008}.}
\begin{equation} \label{eq:windowconv}
C_{k - 1}(\cdot, x_{k - 1, j}) = \sum_{l = -1}^{n_{\mathrm{w}} + 1} \Gamma_{k,l} V_k(\cdot, x_{k, j + l}), \qquad \Gamma_{k,l} = \frac{2 e^{-r \Delta t}}{L \Delta t} \sideset{}{'}\sum_{n = 0}^{F_{\mathrm{w}}} w_{n,l} \operatorname{Re} \left\{ e^{-\iu \nu_n B_- \Delta t} \, U_k(\nu_n) \right\},
\end{equation}
where $\nu_n = n \pi / (L \Delta t)$ and the real part acts on the matrix elements in the real eigenbasis. In the Galerkin basis each $\Gamma_{k,l}$ is a real matrix of size $M$, and the convolution in $j$ is evaluated by fast Fourier transforms. The two nodes beyond the ends of $\mathcal{I}_k$ enter only through stencils at the ends of a window, where the kernel is negligible, and their values are extrapolated linearly.

Killing sets the value to zero at the barriers. When exercise is available, however, $V_k(s, x)$ tends to the exercise value $(x / t_k - K_A)^+$ as $s$ approaches a barrier from inside $D$. As noted in \cref{sec:algorithm}, its eigenfunction coefficients then decay only like $n^{-1}$ in the constant-volatility case, and closely spaced dates leave little time for the diffusion to damp them. For artificial barriers we therefore multiply the exercise value by a cutoff $\zeta(s)$. The function $\zeta$ is infinitely differentiable, takes values in $[0, 1]$, vanishes within a distance $\epsilon_1$ of each barrier and equals one at distances greater than $\epsilon_1 + \epsilon_2$. The value at every exercise date then vanishes at both barriers. Like the flattened integrand of \cref{prop:flat}, the cutoff modifies the contract only near the artificial barriers, and its effect on the price must be measured. For contractual barriers the defect is part of the problem and must be resolved by the eigenbasis.

The maximum in \eqref{eq:dynprog} makes $V_k(s, \cdot)$ kinked at the exercise boundary. A cubic interpolant across a kink inside a cell generally has a pointwise error of order $\Delta x$. Its contribution integrated over the affected cell is of order $\Delta x^2$, with a sign that depends on the position of the kink within the cell. We therefore use separate polynomial expressions on the two sides of an approximate boundary and integrate these expressions exactly. In our tests the exercised nodes at a fixed price form an interval that extends to the upper end of $\mathcal{I}_k$, except in the band where $\zeta$ rises from zero to one.

Let $[x_{k,j}, x_{k, j + 1}]$ be the cell that ends at the first exercised node. In this cell the approximate boundary is the root of the difference between the exercise value, which is linear in $x$ there, and the cubic interpolant of the stored continuation values $C_k$. These are smooth across the boundary, so their interpolant is accurate on both sides of it. On the three cells whose interpolation stencils straddle the boundary, the interpolant of $V_k$ is replaced by the interpolant of $C_k$ below the boundary and by the exercise value above it, and the integrals in \eqref{eq:windowcoef} over these cells are computed exactly. The resulting correction to \eqref{eq:windowconv} involves only these cells. Its sum over the window frequencies is evaluated by one fast Fourier transform per boundary cell. For a Put, the exercise payoff $(K_A - x / t_k)^+$ is used on the exercise side of each boundary, with the same cutoff when applicable.

The work per bucket consists of $F_{\mathrm{w}} + 1$ matrix exponentials of size $M$, computed once for buckets of equal length and volatility. The work per exercise date consists of the projection of the stored values onto the eigenbasis at every grid node, the convolution \eqref{eq:windowconv}, the boundary correction and the evaluation at the price nodes. The grid on $\mathcal{I}_k$ has $k n_{\mathrm{w}} + 1$ nodes, so at fixed resolution the total work grows like the square of $N_{\mathrm{ex}}$. A kink in $x$ at $t_k$ also becomes, after one bucket, a feature in price of width of order $\varsigma \sqrt{\Delta t}$, which the eigenbasis must resolve. Together with the growth of $F_{\mathrm{w}}$, this suggests $M$ and $F_{\mathrm{w}}$ proportional to $N_{\mathrm{ex}}^{1/2}$, so the total work grows faster than the square of $N_{\mathrm{ex}}$.

The construction resembles the Bermudan cosine method of \cite{FangOosterlee2009}, in which the transition density over one period is expanded in cosines and the value is integrated separately on both sides of the early-exercise point. Here the transition kernel of a bucket is an operator in price, the expansion variable is the increment of the running integral, and the exercise point becomes a boundary located at every price node.

\subsection{Extrapolation to American exercise} \label{sec:american}

An American Call can be exercised at any time. Splitting a bucket into shorter buckets with the same volatilities leaves the model unchanged, so any refinement of the exercise dates is admissible. Let $V(N_{\mathrm{ex}})$ be the Bermudan price with $N_{\mathrm{ex}}$ equally spaced dates and $V_{\mathrm{Am}}$ the American price. Assume the expansion $V(N_{\mathrm{ex}}) = V_{\mathrm{Am}} - c_1 N_{\mathrm{ex}}^{-1} + c_2 N_{\mathrm{ex}}^{-2} + O(N_{\mathrm{ex}}^{-3})$, with constants $c_1$ and $c_2$ that do not depend on $N_{\mathrm{ex}}$. Eliminating $c_1$ and $c_2$ gives
\begin{equation} \label{eq:richardson3}
V_{\mathrm{Am}} = \frac{8 V(4 N_{\mathrm{ex}}) - 6 V(2 N_{\mathrm{ex}}) + V(N_{\mathrm{ex}})}{3} + O(N_{\mathrm{ex}}^{-3}),
\end{equation}
\cite{GeskeJohnson1984,FangOosterlee2009}. The expansion is an assumption, and its validity must be checked numerically. The formula multiplies the errors of the three Bermudan values by $8/3$, $2$ and $1/3$, so each value must be converged in $M$, $F_{\mathrm{w}}$ and $\Delta x$.

%%%%%%%%%%%%%%%%%%%%%%%%%%%%%%%%%%%%%%%%%%%%%%%%%%%%%%%%%%%%%%%%%%%%%%%%%%%%%%%
\section{Nonzero drift and rational Krylov propagation} \label{sec:extensions}

\subsection{Extension to nonzero drift} \label{sec:drift}

For a spot-defined contract with nonzero cost of carry, the forward coordinates of \cref{rem:variants} move the volatility interfaces and contractual barriers if these are fixed in spot coordinates. The Galerkin construction permits a direct treatment of drift without moving the spatial boundaries. Replace \eqref{eq:sde} by
\begin{equation} \label{eq:driftsde}
d S_t = b_k(S_t) \, dt + \varsigma_k(S_t) \, d W_t, \qquad t \in (t_{k - 1}, t_k],
\end{equation}
where $b_k$ is bounded and continuous on the closed price interval and piecewise continuously differentiable. For a spot price with deterministic, piecewise constant cost of carry $\delta_k$, the drift is $b_k(s) = \delta_k s$. The absorbing boundary conditions and continuity of the solution and its first derivative at the volatility interfaces are unchanged.

The centered Fourier-transformed generator is now
\[
A_k(\xi) = G_k + b_k(s) \partial_s + \iu \xi (M_X - s_c).
\]
We retain the eigenfunctions of the driftless operator $G_k$ and project the drift term onto the same basis. The additional matrix is
\begin{equation} \label{eq:driftmatrix}
(D_k)_{mn} = \int_D e_m^{(k)}(s) \, b_k(s) \, e_n^{(k)\prime}(s) \, m_k(ds).
\end{equation}
The coefficient equation and its generator become
\begin{equation} \label{eq:driftgenerator}
\frac{d z}{d \vartheta} = H_k^{(b)}(\xi) z, \qquad H_k^{(b)}(\xi) = -\Lambda_k + D_k + \iu \xi X_k.
\end{equation}
For $b_k(s) = \delta_k s$, the entries of $D_k$ are again integrals of products of trigonometric functions and polynomials on each layer. Like $X_k$, this matrix is independent of the Fourier frequency and is assembled once per bucket. The recursion \eqref{eq:recursion} applies with $H_k$ replaced by $H_k^{(b)}$. The terminal coefficients, transfer matrices, centering phase and cosine inversion are unchanged. The same replacement applies to the continuation operators for early exercise, with discounting over each continuation interval as in \eqref{eq:continuation}. In particular, the method retains one matrix exponential per bucket and frequency even when the drift is nonzero.

The dissipation estimate must be modified because $D_k$ need not be skew-symmetric. For real $\xi$ the Hermitian part of the projected generator is
\[
\frac{H_k^{(b)}(\xi) + H_k^{(b)}(\xi)^*}{2} = -\Lambda_k + \frac{D_k + D_k^\top}{2}.
\]
Consequently, with
\[
\alpha_k = \lambda_{\max}\left(-\Lambda_k + \frac{D_k + D_k^\top}{2}\right),
\]
we have $\|e^{\vartheta H_k^{(b)}(\xi)}\|_2 \le e^{\vartheta \alpha_k}$ for $\vartheta \ge 0$. This bound follows by differentiating the squared Euclidean norm of the coefficient vector and remains independent of $\xi$. A bound uniform in the number of retained eigenfunctions also follows from the energy estimate. For a trial function $v$, integration by parts gives $\langle v, G_k v \rangle_{\mathbb{H}_k} = -\int_D |v'|^2 \, ds$. The Cauchy--Schwarz and Young inequalities give
\[
\operatorname{Re}\langle v, b_k v' \rangle_{\mathbb{H}_k} \le \frac{1}{2} \int_D |v'|^2 \, ds + \left\|\frac{b_k}{\varsigma_k}\right\|_\infty^2 \|v\|_{\mathbb{H}_k}^2.
\]
Thus $\alpha_k \le \|b_k / \varsigma_k\|_\infty^2$. The residual outside the trial space is now $(\mathrm{Id} - P_k)(b_k \partial_s + \iu \xi (M_X - s_c)) w_M$, so \eqref{eq:residual} alone no longer measures the full residual.

The regularity result of \cref{prop:regularity} does not extend unchanged. For example, at an absorbing barrier the transformed equation implies $G_k w = -b_k w'$ for positive elapsed time, which need not vanish there. In a single layer this limits the coefficient decay to order $n^{-3}$. At an interior interface the continuity of the full generator applied to $w$ does not in general imply continuity of the derivative of $G_k w$. Hence the $O(n^{-5})$ coefficient decay and the faster decay obtained by flattening the integrand cannot be assumed in the presence of drift. The required spatial resolution must be assessed separately. The extension above concerns the Galerkin propagation and its stability, rather than the driftless regularity estimates.

\subsection{Rational Krylov approximation of the exponential action} \label{sec:krylov}

For European claims the recursion \eqref{eq:recursion} requires only the action of each matrix exponential on a coefficient vector, rather than the exponential matrix itself. Let $A = \Delta t_k H_k^{(b)}(\xi)$, with $D_k = 0$ in the absence of drift, and let $\phi \in \mathbb{C}^M$ be the coefficient vector after the change of basis. The eigenvalues of $\Lambda_k$ grow quadratically with the eigenfunction index, which makes polynomial approximation of $e^A \phi$ over the full spectral interval expensive at large $M$. We instead use a shift-and-invert rational Krylov approximation, \cite{MoretNovati2004,ItkinDF2026}.

For a positive shift $\gamma$ such that $\gamma \mathrm{Id} - A$ is nonsingular, the Arnoldi process constructs an orthonormal basis $Q_p$ of the space
\[
\mathcal{K}_p = \operatorname{span}\{\phi, (\gamma \mathrm{Id} - A)^{-1} \phi, \dots, (\gamma \mathrm{Id} - A)^{-(p - 1)} \phi\}, \qquad p \le M.
\]
For $\phi \ne 0$ the first column of $Q_p$ is $\phi / \|\phi\|_2$. Projecting the original generator onto this basis gives the approximation
\begin{equation} \label{eq:krylovaction}
e^A \phi \approx \|\phi\|_2 \, Q_p e^{Q_p^* A Q_p} \mathbf{e}_1,
\end{equation}
where $\mathbf{e}_1$ is the first coordinate vector in $\mathbb{C}^p$. A single LU factorization of $\gamma \mathrm{Id} - A$ is used for all the shifted solves in the Arnoldi process. With dense matrices, the factorization costs $O(M^3)$, the solves and projection cost $O(p M^2 + p^2 M)$, and the reduced exponential costs $O(p^3)$. Thus the cubic factorization cost remains, but the full scaling-and-squaring exponential is replaced by a much smaller one. The transfer matrices and cosine inversion are unchanged.

By \cref{prop:dissipation}, $\|X_k\|_2 \le L / 2$, so the frequency enters the generator through the product $|\xi| L \Delta t_k$. In our tests we use
\[
p = \min\left(M, 26 + \left\lceil |\xi| L \Delta t_k / \pi \right\rceil\right),
\]
with $\gamma = 12$ when $|\xi| L \Delta t_k / \pi \le 128 / 12$ and $\gamma = 24$ otherwise. These are empirical choices, not a general error bound. If $p = M$ we use the dense exponential. At zero frequency and zero drift the action is evaluated directly by the diagonal exponential. With nonzero drift the zero-frequency generator is not diagonal and the rational approximation applies as at the other frequencies. The approximation is tested against dense exponentiation at the same $M$ and $F$. For Bermudan and American claims the existing implementations form and reuse continuation matrices for multiple right-hand sides. Their acceleration by block rational Krylov methods is not investigated here.

%%%%%%%%%%%%%%%%%%%%%%%%%%%%%%%%%%%%%%%%%%%%%%%%%%%%%%%%%%%%%%%%%%%%%%%%%%%%%%%
\section{Numerical experiments} \label{sec:numerics}

\subsection{Implementation and reference values} \label{sec:setup} \label{sec:reference}

All algorithms are implemented in Python. Eigenvalues are located by a Pr\"ufer-angle search, and the number of zeros of each eigenfunction is verified. Except where stated otherwise, all computed values are undiscounted, with $r = 0$, $T = 1$, $S_* = 100$, $K_A = 100$ and unit notional.

All timings are single-threaded wall-clock measurements. The tests with nonzero cost of carry used an Intel Xeon Platinum 8573C, the rational Krylov comparison an Intel Xeon Platinum 8370C, and the remaining timed experiments an Intel Xeon processor at 2.1 GHz. Each table was computed on a single machine, and timing comparisons are made only within a table. The tests with nonzero cost of carry and some runs with closely spaced exercise dates shared the machine with other jobs, so speed-up factors are reported approximately. The Krylov comparison was run sequentially and excludes the initial compilation of the Arnoldi routine. The additional refinement tests report prices only.

The FD benchmark solves $V_t + \frac{1}{2} \varsigma^2 V_{ss} + \frac{s - y}{t} V_y = 0$ in the price $s$ and the average $y$. It uses Strang splitting, \cite{Strang1968}. Each time step $\Delta t$ combines two half steps of Crank--Nicolson finite volumes in price, with a node on every breakpoint and on the spot, and one semi-Lagrangian step in the average along $y \mapsto (t y + s \Delta t) / (t + \Delta t)$ with cubic interpolation, \cite{dHalluin2005}. This map keeps the average inside $D$. At maturity, the first pair of diffusion half steps uses implicit Euler, which is a form of Rannacher smoothing, \cite{Rannacher1984}. This replacement, which we call the implicit-Euler restart, is repeated after each Bermudan exercise date. In the American runs, the maximum is imposed after every time step, but the restart is used only at maturity. The parameter $N_{\mathrm{FD}}$ specifies the target number of price cells, average cells and time steps. Price nodes are adjusted to include the interfaces, and the step count in each bucket is rounded separately. Thus the actual total number of time steps may differ from $N_{\mathrm{FD}}$. The European tests display second-order convergence. For Bermudan tests, the observed orders vary with the grid and exercise schedule.

Each test measures errors against a reference value chosen as follows. For standard European options with time-dependent but price-independent volatility, the reference is the exact Gaussian value of \cref{prop:gauss}. It is computed in closed form and depends on neither numerical method. For double knock-out European options there is no closed form. The reference is the spectral value with the largest basis and cosine cutoff we used, and its accuracy is confirmed independently in two ways. Its transform agrees with a separate finite-volume solution of the transformed equation, integrated exactly in time and extrapolated in the mesh size, and its price agrees with the extrapolated FD price. For Bermudan options there is no closed form either. We compute two independent estimates, the spectral value with the largest $M$, $F$ and $n_x$ and the FD value extrapolated from its two finest grids, and their difference provides an empirical consistency check. For Bermudan options with closely spaced dates, the reference is the FD value extrapolated from three grids with the observed order. For American options we extrapolate converged spectral Bermudan values and compare the result with FD values with exercise after every time step. Neither comparison gives a certified error bound.

\subsection{Accuracy checks} \label{sec:checks}

\Cref{tab:airy} compares the spectral transform for one bucket of one year with the Airy reference of \cref{sec:airy}. The first case has one layer with $\varsigma = 20$ on $(60, 140)$ and an off-center spot $S_* = 110$, so that the transform has no symmetry. The second case uses the ten base volatilities of \cite{Itkin2026NRA} on $(80, 120)$ with $S_* = 101$. In both cases the error decreases roughly like $M^{-5}$, down to about $10^{-11}$ at $M = 192$. Summing coefficients of order $n^{-5}$ bounds the pointwise error only by $M^{-4}$. The additional order is consistent with cancellation in the tail sum, because the values $e_n^{(k)}(S_*)$ oscillate in sign as $n$ increases.

\begin{table}[!htb]
\centering
\caption{One bucket of one year: absolute error of the spectral transform against the Airy reference.}
\label{tab:airy}
\begin{tabular}{r S[table-format=1.1e-1] S[table-format=1.1e-1] S[table-format=1.1e-1]}
\toprule
 & \multicolumn{2}{c}{One layer, $S_* = 110$} & {Ten layers, $S_* = 101$} \\
\cmidrule(lr){2-3} \cmidrule(lr){4-4}
$M$ & {$\xi = 0.05$} & {$\xi = 0.1$} & {$\xi = 0.1$} \\
\midrule
24  & 5.3e-7  & 8.1e-7  & 2.5e-7  \\
48  & 2.2e-8  & 3.7e-8  & 8.5e-9  \\
96  & 6.8e-10 & 1.2e-9  & 3.4e-10 \\
192 & 2.1e-11 & 3.7e-11 & 7.4e-12 \\
\bottomrule
\end{tabular}
\end{table}

For the ten-layer basis with $M = 64$, the closed form \eqref{eq:Xclosed} agrees with the quadrature values of $X_k$ to $6.3 \times 10^{-13}$, while the largest entry is about $8$. For one layer on $(60, 140)$, we computed the coefficients of the transformed solution after one year with $M = 256$. A power law fitted to their envelope for $24 \le n < 120$ has exponent $-5.04$ for the integrand $q(s) = s$ with $\xi = 0.1$, as \cref{prop:regularity} predicts. The same fit gives $-3.01$ for the corridor indicator of $(95, 105)$ with $\xi = 2$, as \cite{Itkin2026NRA} implies.

For a standard Asian option with constant volatility $\varsigma = 20$, we place artificial barriers at $-60$ and $260$, eight standard deviations of the terminal price from the spot. Against the Gaussian transform of \cref{prop:gauss}, the maximum error over $\xi \in \{0.05, 0.1, 0.2, 0.4\}$ at $M = 192$ is $8.7 \times 10^{-9}$ with the plain integrand and $3.5 \times 10^{-11}$ with the flattened integrand of \cref{prop:flat}, $\ell = 130$ and $\beta = 30$. With the flattened integrand and $M = 192$, the floating-strike Call agrees with \cref{prop:gauss} to $7 \times 10^{-11}$ for the three schedules.

For these Gaussian schedules the artificial-barrier and flattening errors can be bounded separately. The centered price is a Brownian motion under a deterministic time change with terminal variance $400$. If $Z = \sup_{t \le 1} |S_t - 100|$, the reflection bound gives $\PP(Z > u) \le 4 \, \mathcal{N}(-u / 20)$. Since the at-the-money Call payoff is at most $Z$, its truncation error at distance $d = 160$ is at most $80 \, \mathcal{N}'(8) = 4.1 \times 10^{-13}$. For a floating-strike Call the corresponding bound is twice as large. Write $\Sigma(t) = \int_0^t \varsigma^2(u) \, du$. The integrand in \eqref{eq:flatpricebound}, with $L_h = 1$ and $\ell = 130$, is
\[
2 \left[\sqrt{\Sigma(t)} \, \mathcal{N}'\left(\frac{\ell}{\sqrt{\Sigma(t)}}\right) - \ell \, \mathcal{N}\left(-\frac{\ell}{\sqrt{\Sigma(t)}}\right)\right].
\]
Numerical integration gives flattening bounds of $9.7 \times 10^{-12}$, $2.4 \times 10^{-11}$ and $6.1 \times 10^{-12}$ for constant volatility, HL and LH, respectively. These bounds are below the smallest price errors reported for the standard European tests.

\subsection{Standard European options} \label{sec:euro}

We price the at-the-money fixed-strike Call of a standard Asian option under the two-bucket schedules of \cref{prop:gauss}. The reference values are the exact Gaussian values $5.5470673$ for HL, $3.4163376$ for LH and $4.6065887$ for constant volatility. The spectral method uses the artificial barriers and the flattened integrand just described, with $F = 96$. The FD solver uses the narrower interval $(-40, 240)$ with a zero second derivative at its ends. \Cref{tab:euro} reports the errors and the times.

\begin{table}[!htb]
\centering
\caption{European at-the-money fixed-strike Call without barriers: absolute error against the Gaussian value of \cref{prop:gauss} and wall-clock time for constant volatility. Times for the other schedules are within a factor of two.}
\label{tab:euro}
\begin{tabular}{l
                S[table-format=1.1e-1]
                S[table-format=1.1e-1]
                S[table-format=1.1e-1]
                S[table-format=2.2]}
\toprule
Method & {HL} & {LH} & {Constant} & {Time (s)} \\
\midrule
Spectral, $M = 48$   & 3.6e-6  & 3.0e-5  & 4.1e-6  & 0.09 \\
Spectral, $M = 96$   & 1.0e-7  & 4.1e-7  & 1.6e-7  & 0.56 \\
Spectral, $M = 192$  & 1.4e-10 & 5.7e-10 & 2.3e-10 & 3.9  \\
FD, $N_{\mathrm{FD}} = 100$ & 2.5e-2  & 3.8e-2  & 2.9e-2  & 0.1  \\
FD, $N_{\mathrm{FD}} = 200$ & 6.2e-3  & 9.4e-3  & 7.3e-3  & 0.7  \\
FD, $N_{\mathrm{FD}} = 400$ & 1.5e-3  & 2.3e-3  & 1.8e-3  & 7.3  \\
FD, $N_{\mathrm{FD}} = 800$ & {--}    & {--}    & 4.6e-4  & 83.0   \\
\bottomrule
\end{tabular}
\end{table}

With $M = 48$ the spectral method takes about a tenth of a second, and its errors lie between $4 \times 10^{-6}$ and $3 \times 10^{-5}$. The FD solver needs 7 seconds for errors near $2 \times 10^{-3}$ and 83 seconds for $4.6 \times 10^{-4}$. Its errors decrease by a factor of four per doubling of $N_{\mathrm{FD}}$, in line with second order. At that order an FD error of $4 \times 10^{-6}$ would require $N_{\mathrm{FD}}$ of about 8000, which we did not attempt. The spectral method reaches $10^{-10}$ in about 4 seconds.

\subsection{Double knock-out European options} \label{sec:kores}

We use the barriers $60$ and $140$ with the two-bucket schedules of \cref{prop:gauss}, and the twelve-bucket surface of \cite{Itkin2026NRA} on the breakpoints 80, 85, 89.5, 93.5, 97, 100, 103, 106.5, 110.5, 115 and 120 with knock-out at $80$ and $120$. The base layer volatilities are
\[
(\varsigma_1^{(0)}, \dots, \varsigma_{10}^{(0)}) = (18, 15, 12.5, 11, 10, 9.5, 10, 11, 12.5, 14).
\]
For layer $i = 1, \dots, 10$ and bucket $k = 1, \dots, 12$, the surface uses
\begin{equation} \label{eq:testsurface}
\theta_k = \frac{k - 1/2}{12}, \qquad
\varsigma_{i,k} = \varsigma_i^{(0)} (1.2 - 0.4 \, \theta_k) + \frac{2 (\theta_k - 0.5) (i - 5.5)}{4.5},
\end{equation}
where $\varsigma_i^{(0)}$ is the corresponding base volatility and every bucket has length $1/12$.

The reference values are the spectral values with $M = 128$ and $F = 256$ for the two-bucket schedules and with $M = 192$ and $F = 256$ for the surface. They are $4.254013616$ for HL, $2.694385343$ for LH, $3.581199466$ for constant volatility and $1.654425105$ for the surface. Their transforms agree with the finite-volume solution of the transformed equation to $1.1 \times 10^{-10}$, $5.5 \times 10^{-10}$ and $9.9 \times 10^{-10}$ at $\xi = 0.02$, $0.05$ and $0.1$ for HL, and to $8.0 \times 10^{-12}$ and $2.2 \times 10^{-11}$ at $\xi = 0.05$ and $0.1$ for the surface. The FD prices extrapolated from their two finest grids agree with them to $1 \times 10^{-9}$ for HL, $1.2 \times 10^{-7}$ for LH, $4 \times 10^{-8}$ for constant volatility and $8 \times 10^{-7}$ for the surface. The survival probabilities are $0.908999$ for the three schedules and $0.830168$ for the surface, as in \cite{Itkin2026NRA}.

The transform of the average decays slowly. For HL its modulus is $3.7 \times 10^{-5}$ at $\omega = 1.2$, $2.5 \times 10^{-7}$ at $\omega = 2$ and $3.7 \times 10^{-11}$ at $\omega = 4$. On the narrower surface domain it is $2.0 \times 10^{-7}$ at $\omega = 4$ and $1.1 \times 10^{-11}$ at $\omega = 8$. We therefore use $F = 64$ for the two-bucket schedules and $F = 64$ or $96$ for the surface, which keeps the inversion error below the spatial error. \Cref{tab:ko,tab:kosurf} report the errors and the times.

\begin{table}[!htb]
\centering
\caption{Double knock-out at-the-money fixed-strike Call on $(60, 140)$: absolute error against the reference values and wall-clock time for constant volatility. The spectral method uses $F = 64$.}
\label{tab:ko}
\begin{tabular}{l
                S[table-format=1.1e-1]
                S[table-format=1.1e-1]
                S[table-format=1.1e-1]
                S[table-format=1.2]}
\toprule
Method & {HL} & {LH} & {Constant} & {Time (s)} \\
\midrule
Spectral, $M = 32$          & 1.5e-6 & 4.1e-6 & 1.8e-6 & 0.03 \\
Spectral, $M = 48$          & 2.0e-7 & 5.4e-7 & 2.3e-7 & 0.10 \\
Spectral, $M = 64$          & 4.5e-8 & 1.2e-7 & 5.4e-8 & 0.19 \\
FD, $N_{\mathrm{FD}} = 100$ & 2.9e-3 & 3.4e-3 & 3.0e-3 & 0.1  \\
FD, $N_{\mathrm{FD}} = 200$ & 7.1e-4 & 8.5e-4 & 7.5e-4 & 0.8  \\
FD, $N_{\mathrm{FD}} = 400$ & 1.8e-4 & 2.1e-4 & 1.9e-4 & 9.6  \\
\bottomrule
\end{tabular}
\end{table}

\begin{table}[!htb]
\centering
\caption{Double knock-out at-the-money fixed-strike Call on the twelve-bucket surface with knock-out at 80 and 120: absolute error against the reference value and wall-clock time.}
\label{tab:kosurf}
\begin{tabular}{l
                S[table-format=1.1e-1]
                S[table-format=1.2]}
\toprule
Method & {Error} & {Time (s)} \\
\midrule
Spectral, $M = 48$, $F = 64$ & 2.1e-8 & 0.72 \\
Spectral, $M = 64$, $F = 64$ & 1.7e-8 & 1.43 \\
Spectral, $M = 96$, $F = 96$ & 1.0e-9 & 4.62 \\
FD, $N_{\mathrm{FD}} = 100$  & 1.2e-3 & 0.1  \\
FD, $N_{\mathrm{FD}} = 200$  & 2.9e-4 & 0.8  \\
FD, $N_{\mathrm{FD}} = 400$  & 7.3e-5 & 6.7  \\
\bottomrule
\end{tabular}
\end{table}

With $M = 48$ the spectral errors lie between $2 \times 10^{-7}$ and $5.4 \times 10^{-7}$ for the two-bucket schedules after about a tenth of a second. The FD solver needs about 9 seconds for errors near $2 \times 10^{-4}$. With $N_{\mathrm{FD}} = 800$ its error for HL is $4.5 \times 10^{-5}$. On the surface the spectral method reaches $2.1 \times 10^{-8}$ in 0.7 seconds and $1.0 \times 10^{-9}$ in 4.6 seconds, against $7.3 \times 10^{-5}$ in 6.7 seconds for FD. The barrier domains are narrow relative to the volatility, so a small basis resolves them, and the spectral errors are smaller than in the barrier-free case at equal $M$.

\subsection{European options with nonzero cost of carry} \label{sec:driftnum}

We consider two tests of the extension in \cref{sec:drift}. Both use $T = 1$, $S_* = K_A = 100$, $r = 0.05$, zero dividends and $b_k(s) = r s$. Prices in this subsection are discounted. The first test uses constant absolute volatility $\varsigma = 20$ and no contractual barriers. The second uses the twelve-bucket, ten-layer surface \eqref{eq:testsurface} with contractual barriers at $80$ and $120$. This separates the effect of drift from that of volatility interfaces and changes of basis between buckets.

In the first test the unconstrained spot is Gaussian and its arithmetic average has mean $E_A$ and variance $v_A$ given by
\[
E_A = \frac{S_* (e^{r T} - 1)}{r T}, \qquad v_A = \frac{\varsigma^2}{T^2} \int_0^T \left(\frac{e^{r (T - u)} - 1}{r}\right)^2 du.
\]
The exact Call value is
\[
e^{-r T} \left[(E_A - K_A) \mathcal{N}(d) + \sqrt{v_A} \, \mathcal{N}'(d)\right], \qquad d = \frac{E_A - K_A}{\sqrt{v_A}}.
\]
For the stated parameters this gives $5.7781597267$. Both numerical methods use artificial absorbing barriers at $-100$ and $300$ in the first test. The error due to these barriers is negligible at the reported accuracy. Indeed, $e^{-r t} S_t - S_*$ is a Gaussian martingale with quadratic variation bounded by $\varsigma^2 (1 - e^{-2 r T}) / (2 r)$. Exit through either barrier implies that this martingale reaches at least one of the levels $300 e^{-r T} - S_*$ and $-100 e^{-r T} - S_*$. The reflection principle bounds the exit probability by $2.1 \times 10^{-21}$, and the Cauchy--Schwarz inequality bounds the discounted Call value lost on exit by $5.3 \times 10^{-10}$. The plain price integrand is used in both tests.

The FD benchmark described in \cref{sec:setup} includes $b_k(s) V_s$ in the price operator in the two Crank--Nicolson half steps, using a centered three-point approximation on the interface-fitted grid. The average step is unchanged. Both methods discount the terminal-payoff expectation by $e^{-r T}$. The Airy reference for the driftless problem is not used here.

\Cref{tab:driftnum} reports the results for $F = 128$. Increasing $F$ to $256$ at $M = 96$ changes the constant-volatility value by $4.3 \times 10^{-9}$ and leaves the tiled-volatility value unchanged to the displayed precision. These differences are small relative to the spatial errors. The timings in this table include setup and pricing.

\begin{table}[!htb]
\centering
\caption{Discounted European Asian Calls with nonzero cost of carry. The spectral calculations use $F = 128$. The FD reference is the Richardson extrapolation from the two finest grids. The dash in the tiled spectral column denotes a calculation not completed.}
\label{tab:driftnum}
\begin{tabular}{l r r r r}
\toprule
 & \multicolumn{2}{c}{Constant volatility} & \multicolumn{2}{c}{Tiled volatility} \\
\cmidrule(lr){2-3} \cmidrule(lr){4-5}
Method & Price & Time (s) & Price & Time (s) \\
\midrule
Spectral, $M = 48$ & 5.785397214 & 0.52 & 2.050927856 & 1.90 \\
Spectral, $M = 96$ & 5.779096281 & 1.00 & 2.050937221 & 9.58 \\
Spectral, $M = 192$ & 5.778281276 & 5.76 & 2.050939928 & 68.34 \\
Spectral, $M = 384$ & 5.778175322 & 46.42 & -- & -- \\
FD, $N_{\mathrm{FD}} = 100$ & 5.720056630 & 0.27 & 2.049749973 & 0.55 \\
FD, $N_{\mathrm{FD}} = 200$ & 5.763880364 & 1.24 & 2.050640422 & 2.19 \\
FD, $N_{\mathrm{FD}} = 400$ & 5.774597394 & 9.87 & 2.050864504 & 14.84 \\
FD, $N_{\mathrm{FD}} = 800$ & 5.777268967 & 110.56 & 2.050921040 & 110.72 \\
FD, extrapolated & 5.778159491 & -- & 2.050939885 & -- \\
Exact Gaussian & 5.778159727 & -- & -- & -- \\
\bottomrule
\end{tabular}
\end{table}

\begin{figure*}[!htb]
\centering
\begin{minipage}[t]{0.48\textwidth}
\centering
\textbf{(a)}\\[-0.4em]
\includegraphics[width=\textwidth]{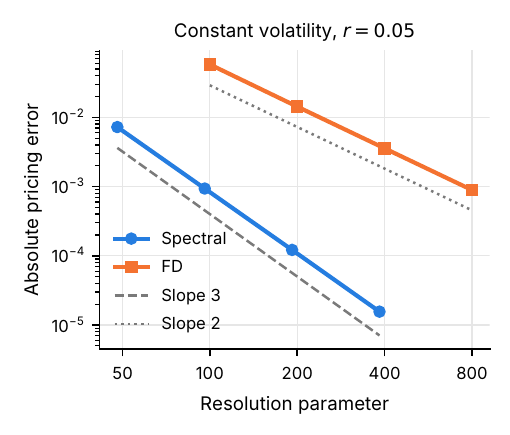}
\end{minipage}\hfill
\begin{minipage}[t]{0.48\textwidth}
\centering
\textbf{(b)}\\[-0.4em]
\includegraphics[width=\textwidth]{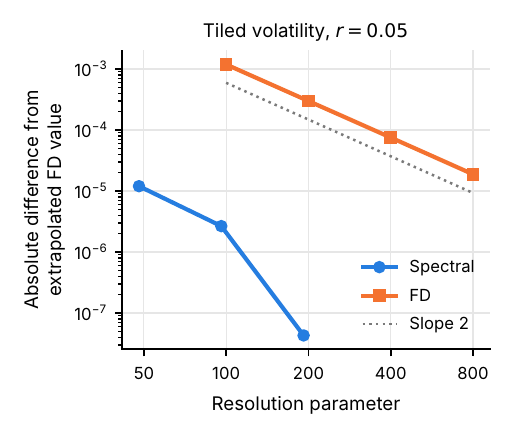}
\end{minipage}
\caption{Convergence of the European Asian Call prices with nonzero cost of carry. Panel (a) shows the absolute pricing error in the constant-volatility test, measured against the exact Gaussian value. Panel (b) shows the absolute difference from the extrapolated FD reference in the tiled-volatility test. The spectral resolution parameter is the number $M$ of retained eigenfunctions, and the FD resolution parameter is the target grid size $N_{\mathrm{FD}}$. The guide slopes illustrate the observed third-order spectral decay in panel (a) and the second-order FD decay in both panels.}
\label{fig:driftplots}
\end{figure*}

For constant volatility the spectral error falls from $7.2 \times 10^{-3}$ at $M = 48$ to $1.6 \times 10^{-5}$ at $M = 384$, as shown in panel (a) of \cref{fig:driftplots}. The observed order is close to three, lower than in the driftless case. In a single layer the drift limits the coefficient decay to order $n^{-3}$, as noted in \cref{sec:drift}. As in \cref{tab:airy}, the observed pointwise order exceeds that of the tail bound by one. The errors of the FD solver decrease approximately quadratically, and extrapolation from $N_{\mathrm{FD}} = 400$ and $800$ gives a value within $2.4 \times 10^{-7}$ of the exact Gaussian value. The spectral value at $M = 96$ is already comparable in accuracy to the unextrapolated FD value on the finest grid.

For tiled volatility, panel (b) of \cref{fig:driftplots} shows a similar advantage of the spectral method over the unextrapolated FD solver. The ratios of successive FD price increments are $3.97$ and $3.96$, consistent with second-order convergence. The extrapolated FD value is $2.050939885$. The spectral values at $M = 48$, $96$ and $192$ differ from this estimate by $1.2 \times 10^{-5}$, $2.7 \times 10^{-6}$ and $4.3 \times 10^{-8}$, respectively. The last difference measures agreement between two numerical approximations, not a certified error against an exact solution. In particular, the $M = 48$ spectral value is closer to the extrapolated reference than the FD value with $N_{\mathrm{FD}} = 800$. The experiments confirm that the drift matrix can be included without changing the trigonometric basis or the bucket transfer matrices. They do not establish a general spatial convergence order for layered volatility with drift.

\subsection{Performance of rational Krylov propagation} \label{sec:krylovnum}

We repeat the double knock-out European Call test on the twelve-bucket surface \eqref{eq:testsurface}, with barriers at $80$ and $120$, for zero cost of carry and for $r = 0.05$ with zero dividends. The parameters are those of the preceding European tests. We compare the dense scaling-and-squaring exponential with the rational Krylov action \eqref{eq:krylovaction}, keeping the spatial basis, quadrature, transfer matrices and cosine cutoff identical. Both calculations include all $F + 1$ transform frequencies, and the prices with nonzero cost of carry are discounted. The two methods share the same assembled matrices. In this experiment $M = F$, and the largest Krylov dimensions are $32$ and $34$ for $M = 64$ and $96$, respectively.

\begin{table}[!htb]
\centering
\caption{Rational Krylov acceleration on the twelve-bucket surface. The common setup time includes eigenbasis and matrix construction. The dense and Krylov columns give the additional time for transform propagation and inversion. The price difference is measured at identical $M$ and $F$.}
\label{tab:krylov}
\begin{tabular}{r r r r r r}
\toprule
Cost of carry & $M = F$ & Setup (s) & Dense (s) & Krylov (s) & Price difference \\
\midrule
0.00 & 64 & 0.50 & 1.01 & 0.82 & $1.50 \times 10^{-13}$ \\
0.00 & 96 & 0.81 & 4.24 & 2.15 & $6.63 \times 10^{-13}$ \\
0.05 & 64 & 0.46 & 0.95 & 0.71 & $1.71 \times 10^{-13}$ \\
0.05 & 96 & 0.82 & 4.89 & 1.99 & $9.77 \times 10^{-13}$ \\
\bottomrule
\end{tabular}
\end{table}

\Cref{tab:krylov} reports single-run wall-clock timings. The setup time is common to both methods and should be added to either propagation time for a single price. At $M = F = 96$ the rational approximation reduces the propagation time by factors of about $2.0$ and $2.5$ for zero and nonzero cost of carry, respectively. Including the common setup, the corresponding factors are about $1.7$ and $2.0$. Across the four tests the largest absolute difference in the computed complex transforms is below $2.2 \times 10^{-13}$ and the price differences are below $10^{-12}$. These are differences between exponential-action algorithms, not estimates of the spatial or cosine truncation error. The comparison demonstrates acceleration of the European Galerkin calculation without a material loss of accuracy at the tested resolutions.

\subsection{Bermudan options} \label{sec:berm}

We price the at-the-money Bermudan Call with monthly exercise under constant volatility $\varsigma = 20$ and under the HL schedule split into twelve monthly buckets. Both methods use absorbing barriers at $0$ and $200$, five standard deviations of the terminal price from the spot, so they solve the same killed problem. The integrand is not flattened. The errors below concern this common problem and do not include an estimate of the truncation error relative to an unconstrained Bermudan claim. \Cref{tab:berm} reports the values and the times.

\begin{table}[!htb]
\centering
\caption{Bermudan at-the-money fixed-strike Call with monthly exercise and barriers at 0 and 200: values and wall-clock times. The extrapolated FD value combines $N_{\mathrm{FD}} = 400$ and $800$ by the Richardson rule for second order.}
\label{tab:berm}
\begin{tabular}{l
                S[table-format=1.6]
                S[table-format=3.1]
                S[table-format=1.6]
                S[table-format=2.1]}
\toprule
 & \multicolumn{2}{c}{Constant volatility} & \multicolumn{2}{c}{HL schedule} \\
\cmidrule(lr){2-3} \cmidrule(lr){4-5}
Method & {Value} & {Time (s)} & {Value} & {Time (s)} \\
\midrule
Spectral, $M = 48$, $F = 256$, $n_x = 1024$  & 5.140359 & 1.6  & 6.150273 & 2.0  \\
Spectral, $M = 64$, $F = 256$, $n_x = 1024$  & 5.139762 & 3.2  & {--}     & {--} \\
Spectral, $M = 64$, $F = 512$, $n_x = 2048$  & 5.139457 & 7.1  & 6.149899 & 7.2  \\
Spectral, $M = 96$, $F = 512$, $n_x = 2048$  & 5.139529 & 17.9 & 6.149937 & 17.6 \\
Spectral, $M = 128$, $F = 512$, $n_x = 2048$ & 5.139539 & 40.7 & {--}     & {--} \\
Spectral, $M = 128$, $F = 1024$, $n_x = 4096$ & 5.139523 & 104.2 & {--}     & {--} \\
FD, $N_{\mathrm{FD}} = 100$                  & 5.118508 & 0.1  & 6.134140 & 0.1  \\
FD, $N_{\mathrm{FD}} = 200$                  & 5.136121 & 0.7  & 6.147131 & 0.7  \\
FD, $N_{\mathrm{FD}} = 400$                  & 5.138918 & 6.1  & 6.149312 & 6.0  \\
FD, $N_{\mathrm{FD}} = 800$                  & 5.139368 & 73.0   & 6.149780 & 79.0   \\
FD, extrapolated                             & 5.139518 & {--} & 6.149936 & {--} \\
\bottomrule
\end{tabular}
\end{table}

The reference values follow from \cref{sec:reference}. For constant volatility the finest spectral value is $5.139523$, and the FD value extrapolated from $N_{\mathrm{FD}} = 400$ and $800$ is $5.139518$. The two independent estimates agree to $5 \times 10^{-6}$, and we take $5.139523$ as reference. For HL the corresponding values are $6.149937$ and $6.149936$, and we take $6.149937$ as reference. Against these references the spectral method with $M = 64$ and $F = 256$ has an error of $2.4 \times 10^{-4}$ after 3.2 seconds for constant volatility, while the FD solver needs 73 seconds for $1.6 \times 10^{-4}$. With $M = 64$ and $F = 512$ the spectral error is $6.6 \times 10^{-5}$ after 7.1 seconds, below the error of the finest FD grid. Under HL the spectral method with $M = 48$ has an error of $3.4 \times 10^{-4}$ after 2.0 seconds, and with $M = 64$ and $F = 512$ an error of $3.8 \times 10^{-5}$ after 7.2 seconds, against $1.6 \times 10^{-4}$ after 79 seconds for FD.

At the accuracy of FD with $N_{\mathrm{FD}} = 400$ the spectral method is about three to four times faster. At the accuracy of FD with $N_{\mathrm{FD}} = 800$ it is more than ten times faster and also more accurate. The advantage is smaller than for European options, because the maximum at each exercise date creates kinks that slow the convergence of both methods. For constant volatility the early-exercise premium is about $0.53$, or 12 percent of the European value $4.606559$ under the same barriers. This European value lies $3.0 \times 10^{-5}$ below the barrier-free Gaussian value $4.6065887$, which indicates the size of the truncation error caused by these barriers.

We also price a monthly Bermudan Call on the surface \eqref{eq:testsurface}, with contractual knock-out barriers at $80$ and $120$. This test includes changes in volatility across both price layers and time buckets. \Cref{tab:bermsurface} reports the computed values. The finest spectral value is $2.293925837$. A second-order extrapolation of the two FD values gives $2.293926021$, a difference of $1.8 \times 10^{-7}$. The spectral changes under refinement are consistent with this agreement. The comparison validates the Bermudan recursion on the layered surface without introducing a domain-truncation error.

\begin{table}[!htb]
\centering
\caption{Monthly Bermudan at-the-money Call on the twelve-bucket surface, with knock-out at $80$ and $120$. The FD extrapolation uses the two displayed grids and an assumed second-order error. The last column shows the relative difference in basis points versus the FD extrapolated value.}
\label{tab:bermsurface}
\begin{tabular}{l S[table-format=1.9] S[table-format=+1.4]}
\toprule
Method & {Value} & {Rel. diff. vs FD extrap. (bps)} \\
\midrule
Spectral, $M = 48$, $F = 256$, $n_x = 1024$ & 2.293931198 & +0.0226 \\
Spectral, $M = 64$, $F = 512$, $n_x = 2048$ & 2.293926211 & +0.0008 \\
Spectral, $M = 96$, $F = 512$, $n_x = 2048$ & 2.293926251 & +0.0010 \\
Spectral, $M = 128$, $F = 1024$, $n_x = 4096$ & 2.293925837 & -0.0008 \\
FD, $N_{\mathrm{FD}} = 400$ & 2.293839134 & -0.3788 \\
FD, $N_{\mathrm{FD}} = 800$ & 2.293904300 & -0.0947 \\
FD, extrapolated & 2.293926021 & 0.0000 \\
\bottomrule
\end{tabular}
\end{table}

For closely spaced exercise dates, the fixed-resolution spectral values need not increase with the exercise set. At $M = 64$, the constant-volatility price falls from $5.222797$ for $48$ dates to $5.216501$ for $96$ dates. Increasing $M$ to $96$ gives $5.228170$ and $5.242963$, respectively, restoring the ordering for this pair. Independent refinement of the price quadrature has a much smaller effect. The complete diagnostics of the cosine representation for closely spaced dates are reported in the appendix.

\subsection{Closely spaced exercise dates and American exercise} \label{sec:windowres}

We price the at-the-money Bermudan Call under constant volatility $\varsigma = 20$, with the barriers $0$ and $200$ of \cref{sec:berm} and $N_{\mathrm{ex}} = 48$, $96$ and $192$ equally spaced exercise dates, by the window construction of \cref{sec:window}. Both methods multiply the exercise value by the cutoff $\zeta$ with $\epsilon_1 = 5$ and $\epsilon_2 = 15$. The FD solver uses the implicit-Euler restart after each exercise date. As described in \cref{sec:reference}, the reference for each $N_{\mathrm{ex}}$ extrapolates the FD values with $N_{\mathrm{FD}} = 400$, $800$ and $1600$.

\Cref{tab:kink} isolates the treatment of the kink. With linear interpolation the values converge slowly. One-sided cubic stencils at the strike node treat the kink only where the boundary passes through that node, and the values then do not converge monotonically. With the exact integration at the boundary, halving $\Delta x$ changes the value by $1.2 \times 10^{-3}$ and then by $4.7 \times 10^{-5}$, a ratio of about 25. Fourth-order convergence would give a ratio of 16. With only two increments, we take this as an indication of convergence of at least fourth order rather than as a measured order. A European check with the exercise disabled, at $48$ dates with $M = 96$ and $n_{\mathrm{w}} = 104$, reproduces the cosine value $4.606559$ for the same barriers to $2.5 \times 10^{-7}$.

\begin{table}[!htb]
\centering
\caption{Bermudan at-the-money Call with $48$ exercise dates, constant volatility and the cutoff $\zeta$: values of the window construction with $M = 96$ and $F_{\mathrm{w}} = 256$ for three treatments of the exercise kink and three grid spacings $\Delta x = 200 \, \Delta t / n_{\mathrm{w}}$.}
\label{tab:kink}
\begin{tabular}{l S[table-format=1.6] S[table-format=1.6] S[table-format=1.6]}
\toprule
Treatment of the kink & {$n_{\mathrm{w}} = 52$} & {$n_{\mathrm{w}} = 104$} & {$n_{\mathrm{w}} = 208$} \\
\midrule
Linear interpolation                         & 5.237672 & 5.229828 & 5.228329 \\
Cubic, one-sided stencils at the strike node & 5.204931 & 5.232776 & 5.227803 \\
Cubic, exact integration at the boundary     & 5.226453 & 5.227617 & 5.227665 \\
\bottomrule
\end{tabular}
\end{table}

Two further resolutions must grow as the dates come closer. The first is $F_{\mathrm{w}}$. At $48$ dates with $M = 128$, raising $F_{\mathrm{w}}$ from $256$ to $512$ changes the value by $2.6 \times 10^{-6}$. At $96$ dates, $F_{\mathrm{w}} = 256$ is not enough. Raising $M$ from $128$ to $160$ at this $F_{\mathrm{w}}$ lowers the value by $1.45 \times 10^{-4}$, and raising $F_{\mathrm{w}}$ to $512$ at $M = 160$ restores it by $1.53 \times 10^{-4}$. A larger basis resolves more of the conditional structure of the kernel, so the truncation in frequency matters more. With $F_{\mathrm{w}} = 512$ and $768$ the values at $M = 160$ differ by $8 \times 10^{-6}$. These observations agree with the decay of the terms of \eqref{eq:windowcont} with the bridge variance. We use $F_{\mathrm{w}} = 256$, $512$ and $1024$ for $48$, $96$ and $192$ dates.

The second is the price resolution. With adequate $F_{\mathrm{w}}$, the values for $M = 128$ and $160$ differ by $1.3 \times 10^{-5}$ at $48$ dates, and the values for $M = 128$, $160$ and $192$ lie within $1.9 \times 10^{-5}$ of each other at $96$ dates. At $192$ dates, $M = 128$ with $F_{\mathrm{w}} = 768$ lies $1.8 \times 10^{-4}$ below the reference, while $M = 160$ and $192$ with $F_{\mathrm{w}} = 1024$ lie $8.2 \times 10^{-5}$ and $1.8 \times 10^{-5}$ above it. Halving the grid spacing from $n_{\mathrm{w}} = 104$ changes the value by $2.9 \times 10^{-5}$ at $48$ dates and by $2.7 \times 10^{-6}$ at $96$ dates. At $48$ dates this change is comparable to the effect of $M$, so we use the refined value where accuracy at this level matters.

The construction also applies to monthly exercise. Without the cutoff and with $M = 128$, $F_{\mathrm{w}} = 128$ and $n_{\mathrm{w}} = 208$, it reproduces the reference $5.139523$ of \cref{sec:berm} to $1.3 \times 10^{-5}$ in 6.0 seconds. The cosine representation reaches comparable accuracy in \cref{tab:berm} after 18 seconds.

\begin{table}[!htb]
\centering
\caption{Bermudan at-the-money Call with $N_{\mathrm{ex}}$ equally spaced exercise dates, constant volatility and the cutoff $\zeta$: values, wall-clock times of the window construction with $n_{\mathrm{w}} = 104$ and of the FD solver with the restart after each exercise date, and relative difference in bps with respect to the FD reference value. The FD reference extrapolates the three FD values with the observed order given in parentheses. Both methods' timings include setup and pricing, including eigenbasis and matrix construction for the window method.}
\label{tab:window}
\begin{tabular}{r l S[table-format=1.6] S[table-format=3.1] S[table-format=-1.2]}
\toprule
{$N_{\mathrm{ex}}$} & Method & {Value} & {Time (s)} & {$\Delta$ vs FD ref (bps)} \\
\midrule
48  & Window, $M = 128$, $F_{\mathrm{w}} = 256$  & 5.227747 & 24.2  & -0.07 \\
    & FD, $N_{\mathrm{FD}} = 400$                & 5.226922 & 4.8   & -1.65 \\
    & FD, $N_{\mathrm{FD}} = 800$                & 5.227611 & 51.7  & -0.33 \\
    & FD, $N_{\mathrm{FD}} = 1600$               & 5.227750 & 572.1 & -0.07 \\
    & FD reference (order 2.30)                  & 5.227786 & {--}  &  0.00 \\
\midrule
96  & Window, $M = 128$, $F_{\mathrm{w}} = 512$  & 5.244576 & 88.9  &  0.00 \\
    & Window, $M = 160$, $F_{\mathrm{w}} = 512$  & 5.244571 & 133.4 & -0.01 \\
    & FD, $N_{\mathrm{FD}} = 400$                & 5.243541 & 6.1   & -1.97 \\
    & FD, $N_{\mathrm{FD}} = 800$                & 5.244375 & 61.9  & -0.38 \\
    & FD, $N_{\mathrm{FD}} = 1600$               & 5.244536 & 579.7 & -0.07 \\
    & FD reference (order 2.37)                  & 5.244575 & {--}  &  0.00 \\
\midrule
192 & Window, $M = 160$, $F_{\mathrm{w}} = 1024$ & 5.253312 & 581.9 &  0.16 \\
    & Window, $M = 192$, $F_{\mathrm{w}} = 1024$ & 5.253247 & 836.8 &  0.03 \\
    & FD, $N_{\mathrm{FD}} = 400$                & 5.251946 & 4.7   & -2.44 \\
    & FD, $N_{\mathrm{FD}} = 800$                & 5.253047 & 51.4  & -0.35 \\
    & FD, $N_{\mathrm{FD}} = 1600$               & 5.253203 & 600.0 & -0.05 \\
    & FD reference (order 2.81)                  & 5.253229 & {--}  &  0.00 \\
\bottomrule
\end{tabular}
\end{table}

\Cref{tab:window} compares accuracy and cost. At $48$ dates the window construction with $M = 128$ has an error of $3.9 \times 10^{-5}$ after 24 seconds. The FD solver has errors of $1.8 \times 10^{-4}$ after 52 seconds and $3.5 \times 10^{-5}$ after 572 seconds. At $96$ dates the window construction has an error below $10^{-5}$ after 89 seconds, against $3.9 \times 10^{-5}$ after 580 seconds for the FD solver. At $192$ dates it has an error of $1.8 \times 10^{-5}$ after 837 seconds, against $2.6 \times 10^{-5}$ after 600 seconds. The advantage of the window construction therefore decreases as the dates come closer. Its time grows by a factor of about 3.7 from $48$ to $96$ dates and about 9.4 from $96$ to $192$ dates, because the grid in the running integral, $F_{\mathrm{w}}$ and $M$ all grow. The cost of the FD solver does not depend on the number of exercise dates.

The HL schedule also shows close agreement with the FD reference. We repeat the test with the HL schedule defined after \cref{prop:gauss}, split into equal buckets, with the same barriers, cutoff and FD settings. The bucket kernel then takes two values, and each is computed once. The volatility in the second half of the year is lower and the kernel narrower, so we use $F_{\mathrm{w}} = 512$ for $48$ dates and $F_{\mathrm{w}} = 1024$ for $96$ dates. \Cref{tab:windowhl} reports the values.

\begin{table}[!htb]
\centering
\caption{Bermudan at-the-money Call under the HL schedule with $N_{\mathrm{ex}}$ equally spaced exercise dates and the cutoff $\zeta$: values, wall-clock times of the window construction and of the FD solver with the restart after each exercise date, and relative difference in bps with respect to the FD reference value. The FD reference extrapolates the three FD values with the observed order given in parentheses. The window times exclude eigenbasis and matrix construction, while the FD times include setup.}
\label{tab:windowhl}
\begin{tabular}{r l S[table-format=1.7] S[table-format=3.1] S[table-format=-1.2]}
\toprule
{$N_{\mathrm{ex}}$} & Method & {Value} & {Time (s)} & {$\Delta$ vs FD ref (bps)} \\
\midrule
48 & Window, $M = 128$, $F_{\mathrm{w}} = 512$, $n_{\mathrm{w}} = 104$  & 6.2478723 & 43.5  & -0.04 \\
   & Window, $M = 160$, $F_{\mathrm{w}} = 512$, $n_{\mathrm{w}} = 104$  & 6.2478704 & 65.1  & -0.04 \\
   & Window, $M = 128$, $F_{\mathrm{w}} = 768$, $n_{\mathrm{w}} = 104$  & 6.2478689 & 63.5  & -0.04 \\
   & Window, $M = 128$, $F_{\mathrm{w}} = 512$, $n_{\mathrm{w}} = 208$  & 6.2478963 & 52.7  &  0.00 \\
   & FD, $N_{\mathrm{FD}} = 400$                                        & 6.2471866 & 4.9   & -1.14 \\
   & FD, $N_{\mathrm{FD}} = 800$                                        & 6.2477657 & 51.1  & -0.21 \\
   & FD, $N_{\mathrm{FD}} = 1600$                                       & 6.2478721 & 557.8 & -0.04 \\
   & FD reference (order 2.44)                                          & 6.2478960 & {--}  &  0.00 \\
\midrule
96 & Window, $M = 160$, $F_{\mathrm{w}} = 1024$, $n_{\mathrm{w}} = 104$ & 6.2677665 & 256.3 & -0.01 \\
   & Window, $M = 192$, $F_{\mathrm{w}} = 1024$, $n_{\mathrm{w}} = 104$ & 6.2677669 & 376.5 & -0.01 \\
   & Window, $M = 160$, $F_{\mathrm{w}} = 1536$, $n_{\mathrm{w}} = 104$ & 6.2677665 & 450.6 & -0.01 \\
   & Window, $M = 160$, $F_{\mathrm{w}} = 1024$, $n_{\mathrm{w}} = 208$ & 6.2677711 & 319.1 & -0.00 \\
   & FD, $N_{\mathrm{FD}} = 400$                                        & 6.2667816 & 4.8   & -1.58 \\
   & FD, $N_{\mathrm{FD}} = 800$                                        & 6.2676058 & 49.4  & -0.27 \\
   & FD, $N_{\mathrm{FD}} = 1600$                                       & 6.2677455 & 609.8 & -0.05 \\
   & FD reference (order 2.56)                                          & 6.2677740 & {--}  &  0.00 \\
\bottomrule
\end{tabular}
\end{table}

At $48$ dates, raising $M$ to $160$ or $F_{\mathrm{w}}$ to $768$ changes the value by at most $3.4 \times 10^{-6}$. Halving $\Delta x$ changes it by $2.4 \times 10^{-5}$, and the window value then agrees with the FD reference to $2 \times 10^{-7}$. With $n_{\mathrm{w}} = 104$ the window construction has an error of $2.4 \times 10^{-5}$, comparable to that of the FD solver with $N_{\mathrm{FD}} = 1600$. At $96$ dates, raising $M$ from $160$ to $192$ changes the value by $4 \times 10^{-7}$, raising $F_{\mathrm{w}}$ to $1536$ leaves it unchanged to seven decimal places, and halving $\Delta x$ changes it by $4.6 \times 10^{-6}$. The window construction with $M = 160$ and $n_{\mathrm{w}} = 104$ has an error of $7.5 \times 10^{-6}$, against $2.9 \times 10^{-5}$ for the finest tested FD grid.

We also apply the window construction to the twelve-bucket surface
\eqref{eq:testsurface}, with contractual knock-out barriers at $80$ and $120$.
Exercise remains monthly, while each month is split into four equal propagation
buckets with the same volatility vector. Thus the model and exercise schedule
are unchanged, and the recursion uses $48$ propagation buckets and $12$ exercise
dates. The price integrand and exercise payoff are unmodified. In particular,
no cutoff is applied near the barriers. The FD solver uses the same exercise
dates, with an implicit-Euler restart after exercise but not at the additional
propagation boundaries.

\Cref{tab:windowsurface} reports the results. The finest displayed window value
differs from the second-order FD extrapolation by $7.2 \times 10^{-8}$.
It also agrees with the finest value of the cosine representation in \cref{tab:bermsurface} to $9.4 \times 10^{-8}$. The FD values differ slightly from those of \cref{tab:bermsurface}, because the time steps are rounded separately in each of the $48$ propagation buckets, and the two FD extrapolations differ by $2.1 \times 10^{-7}$. At $M = 64$ and $n_{\mathrm{w}} = 104$, increasing $F_{\mathrm{w}}$ from $128$ to $256$ changes the value by $1.8 \times 10^{-8}$. At $M = 64$ and $F_{\mathrm{w}} = 128$, doubling $n_{\mathrm{w}}$ changes it by $3.1 \times 10^{-7}$. With exercise disabled, the window value is $1.654425085$ at $M = 64$, $F_{\mathrm{w}} = 128$ and $n_{\mathrm{w}} = 104$, within $2.0 \times 10^{-8}$ of the European reference in \cref{sec:kores}. These comparisons test propagation across volatility interfaces and time buckets, together with monthly exercise at contractual barriers. They do not test extrapolation of the exercise schedule to the American limit on this surface.

\begin{table}[!htb]
\centering
\caption{Monthly Bermudan at-the-money Call on the twelve-bucket surface,
with contractual knock-out at $80$ and $120$. Each month contains four
propagation buckets, with exercise only at month ends. Neither method uses a
payoff cutoff. The FD extrapolation combines the $400$ and $800$ grids assuming
second-order error and is an empirical reference.}
\label{tab:windowsurface}
\begin{tabular}{l r}
\toprule
Method & Value \\
\midrule
Window, $M = 48$, $F_{\mathrm{w}} = 128$, $n_{\mathrm{w}} = 104$ & 2.293926352 \\
Window, $M = 64$, $F_{\mathrm{w}} = 128$, $n_{\mathrm{w}} = 104$ & 2.293925252 \\
Window, $M = 64$, $F_{\mathrm{w}} = 256$, $n_{\mathrm{w}} = 104$ & 2.293925269 \\
Window, $M = 64$, $F_{\mathrm{w}} = 128$, $n_{\mathrm{w}} = 208$ & 2.293925566 \\
Window, $M = 96$, $F_{\mathrm{w}} = 256$, $n_{\mathrm{w}} = 208$ & 2.293925743 \\
FD, $N_{\mathrm{FD}} = 200$ & 2.293549069 \\
FD, $N_{\mathrm{FD}} = 400$ & 2.293839484 \\
FD, $N_{\mathrm{FD}} = 800$ & 2.293904233 \\
FD, second-order extrapolation & 2.293925815 \\
\bottomrule
\end{tabular}
\end{table}

Returning to the constant-volatility case, we examine the effect of the cutoff on the contract value. With the same FD grids, it lowers the FD value by $1.82 \times 10^{-4}$ at $48$ dates and $1.69 \times 10^{-4}$ at $96$ dates. These differences were computed without the restart, and they change by less than $2 \times 10^{-6}$ between $N_{\mathrm{FD}} = 400$ and $800$. Without the cutoff, the window construction with $M = 128$ gives $5.227933$ at $48$ dates and $5.244665$ at $96$ dates. For $48$ dates, the comparison uses the refined cutoff value $5.227776$, obtained with $n_{\mathrm{w}} = 208$, giving a reduction of $1.57 \times 10^{-4}$. For $96$ dates, the cutoff value $5.244576$ in \cref{tab:window} gives a reduction of $8.9 \times 10^{-5}$. The differences, $2.5 \times 10^{-5}$ and $8.0 \times 10^{-5}$, estimate the error of the window construction without the cutoff. They grow with the number of dates, as the slowly decaying coefficients near the barriers suggest.

The boundary correction treats only the first exercise crossing at each price node. Additional crossings in the cutoff transition region are handled by the underlying cubic interpolation. Extending the correction to all crossings and quantifying its effect on the price are left for future work.

A narrower cutoff changes the contract less. With $\epsilon_1 = 2$ and $\epsilon_2 = 8$, it lowers the FD value by $2.4 \times 10^{-5}$ at $48$ dates and $2.1 \times 10^{-5}$ at $96$ dates, again computed without the restart. We form reference values for the unmodified contract by adding the effect of the wider cutoff to the FD references of \cref{tab:window}. Subtracting the effect of the narrower cutoff from these gives reference values for the contract with the narrower cutoff. The window construction with $M = 128$ and the narrower cutoff differs from the latter by $-1.7 \times 10^{-5}$ at $48$ dates and $2.6 \times 10^{-5}$ at $96$ dates. It differs from the values for the unmodified contract by $-4.1 \times 10^{-5}$ and $4.5 \times 10^{-6}$.

For constant volatility, the converged Bermudan values for the modified contract are
$5.227776$ for $48$ dates, with $M = 128$, $F_{\mathrm{w}} = 256$ and $n_{\mathrm{w}} = 208$, $5.244571$ for $96$ dates, with $M = 160$ and $F_{\mathrm{w}} = 512$, and $5.253247$ for $192$ dates, with $M = 192$ and $F_{\mathrm{w}} = 1024$. Their increments, $1.680 \times 10^{-2}$ and $8.68 \times 10^{-3}$, have the ratio $1.94$, close to the value $2$ for a leading term of first order in the spacing of the dates. The three-point formula \eqref{eq:richardson3} gives $5.262107$, and first-order extrapolation from $96$ and $192$ dates gives $5.261922$. These extrapolations suggest an American value of $5.2621$ for the modified contract, knocked out at $0$ and $200$. Their difference of about $2 \times 10^{-4}$ is an empirical indication of extrapolation uncertainty, not an error bound. If the cutoff changes the American value by about as much as the Bermudan values, the value without the cutoff is near $5.2623$. For the European claim these barriers change the value by about $3 \times 10^{-5}$, which is below the extrapolation uncertainty.

The FD solver with exercise after every time step gives $5.246924$, $5.256830$ and $5.259903$ for $N_{\mathrm{FD}} = 200$, $400$ and $800$, in 0.8, 8.0 and 97.1 seconds. The numbers of exercise dates, $204$, $396$ and $804$, include maturity and reflect separate rounding of the time steps in the twelve buckets. The grid and the exercise spacing are refined together, so these values alone do not determine the American value accurately. Extrapolation with the empirical order $1.69$ gives $5.261285$, and first- and second-order extrapolations give $5.262976$ and $5.260927$.

The fit $V(N_{\mathrm{ex}}) = 5.262107 - 1.719 / N_{\mathrm{ex}} + 3.408 / N_{\mathrm{ex}}^2$ through the three spectral values, increased by a cutoff effect of about $1.7 \times 10^{-4}$, predicts the Bermudan values with $204$, $396$ and $804$ dates. The FD values lie below the predictions by $7.0 \times 10^{-3}$, $1.1 \times 10^{-3}$ and $2.4 \times 10^{-4}$. For $N_{\mathrm{FD}} = 400$ and $800$ these differences agree in size with the FD errors in the Bermudan tests at the same grids, which are $8.6 \times 10^{-4}$ to $1.3 \times 10^{-3}$ and $1.8 \times 10^{-4}$ to $2.0 \times 10^{-4}$ at $48$, $96$ and $192$ dates. The FD American values are therefore consistent with the extrapolated spectral value once their discretization error is taken into account.

The three spectral Bermudan values took about 17 minutes, most of it at $192$ dates. FD values at the same dates with $N_{\mathrm{FD}} = 1600$ take about 10 minutes each and have errors of $2.6 \times 10^{-5}$ to $3.9 \times 10^{-5}$.

%%%%%%%%%%%%%%%%%%%%%%%%%%%%%%%%%%%%%%%%%%%%%%%%%%%%%%%%%%%%%%%%%%%%%%%%%%%%%%%
\section{Conclusion} \label{sec:conclusion}

The spectral construction for nonlinear range accruals extends to arithmetic Asian options under tiled local volatility. The price replaces the corridor indicator in the additive functional, while the bucket composition, dissipation estimate and residual identity retain their form. The slope of the price integrand creates compatibility defects at barriers and volatility interfaces, with eigenfunction coefficients of order $n^{-5}$. Flattening the integrand near artificial barriers removes the boundary contribution. For price-independent volatility this gives decay faster than any power, whereas the defects at volatility interfaces remain.

For European options one transform evaluation per frequency suffices. Comparisons with exact Gaussian values validate the method and its treatment of artificial barriers. Double knock-out contracts require no domain truncation. On the tested layered surface, their spectral prices agree closely with independent finite-volume transform calculations and extrapolated FD values. The reported accuracy and timing comparisons favor the spectral implementation over the FD solver used here. Replacing dense matrix exponentials by rational Krylov actions further reduces the European propagation time on the tested layered surface by factors of about $2.0$ to $2.5$ at $M = F = 96$, for zero and nonzero cost of carry, with price differences below $10^{-12}$. The common spectral setup is unchanged.

For Bermudan options, a cosine representation in the running integral gives a backward induction without time discretization within a bucket. With monthly exercise, the spectral method was about three to four times faster than the tested FD solver at the accuracy of its grid with $N_{\mathrm{FD}} = 400$, and more than ten times faster, while also more accurate, at the accuracy of its grid with $N_{\mathrm{FD}} = 800$. An additional experiment with volatility varying in price and time confirms agreement between the two methods for a double knock-out Bermudan claim. On the same surface, the window construction agrees with the cosine representation to about $10^{-7}$ and with the extrapolated FD value to $7 \times 10^{-8}$, without a cutoff at the contractual barriers. Refining the exercise dates at fixed resolution can destroy the monotonicity of the computed Bermudan values. Two sources were identified, the nonzero interior limits of the exercise value at the absorbing barriers and the kink at the exercise boundary in the direction of the running integral, whose smoothing through the price diffusion is weak over short intervals.

For closely spaced exercise dates, expanding the transition kernel of each bucket on the window of the increment removes the second source, and a cutoff of the exercise value near artificial barriers removes the first. With exact integration of the piecewise polynomial approximation at the exercise boundary, the tested grid refinements indicate convergence of at least fourth order in the running-integral grid spacing. The values agree with extrapolated FD values to a few times $10^{-5}$ for $48$, $96$ and $192$ dates. Under constant volatility, at matched accuracy the construction was more than an order of magnitude faster than the FD solver for $48$ dates, about six times faster for $96$ dates and comparable for $192$ dates.

Extrapolating the constant-volatility Bermudan values gives an American value consistent with the FD values with exercise after every time step. The numbers of window frequencies and eigenfunctions must grow as the dates come closer. A representation in price adapted to the exercise boundary, the treatment of contractual barriers with closely spaced dates and an evaluation of the residual bound remain topics for further work.

A time-bucketed drift can be included through an additional frequency-independent Galerkin matrix, preserving the bucket recursion and fixed spatial interfaces. The stability bound remains independent of the Fourier frequency, but the driftless coefficient decay estimates need not hold. The European tests with nonzero cost of carry confirm the extension against the Gaussian benchmark and an independently refined FD solution for tiled volatility. The observed spectral convergence for constant volatility is close to third order.

The construction also applies to options on SOFR futures. During the reference period of the future, such an option is an American Asian option on the daily rate, \cite{ItkinKitapbayev2024}, with the short rate in place of the price. Discounting at the short rate shifts the frequency of the transform by the imaginary unit. Mean reversion can be included directly through the drift matrix of \cref{sec:drift}, or removed by an exponential change of variables, which makes the integrand time dependent as in \cref{rem:variants}. Tiled local volatility in the rate would extend the time-dependent constant elasticity of variance model of \cite{ItkinKitapbayev2024}, and the semi-analytical values of that paper could serve as a benchmark.

%%%%%%%%%%%%%%%%%%%%%%%%%%%%%%%%%%%%%%%%%%%%%%%%%%%%%%%%%%%%%%%%%%%%%%%%%%%%%

\section*{Acknowledgments}

\noindent During the preparation of this work, the authors used GPT-6 Astra and Claude Opus 5.5 for the purpose of validating mathematical proofs, reviewing Python source code, and refining the English language and phrasing of the manuscript. Following the use of these tools, the authors thoroughly reviewed, verified, and edited the output. The authors assume full responsibility for the mathematical accuracy, logical integrity of the proofs, and final content of this manuscript.

\section*{Disclosure statement}

No potential conflict of interest was reported by the authors.

\section*{Funding}

No funding was received.

\section*{Disclaimer}

Opinions expressed here are the authors' own and do not represent the views of their employers. A standard disclaimer applies.

%%%%%%%%%%%%%%%%%%%%%%%%%%%%%%%%%%%%%%%%%%%%%%%%%%%%%%%%%%%%%%%%%%%%%%%%%%%%%
\printbibliography[title={References}]

@misc{Itkin2026NRA,
  author = {Itkin, A.},
  title = {Nonlinear range accruals under time-dependent local volatility},
  url    = {https://papers.ssrn.com/sol3/papers.cfm?abstract_id=7722324},
  note   = {SSRN: 7722324},
  year = {2026}
}

@misc{ItkinMuravey2026,
  author = {Itkin, A. and Muravey, D.},
  title = {Spectral Pricing of Corridor Products under Layered Local Volatility},
  year = {2026},
  eprint = {2611.23587},
  archivePrefix = {arXiv},
  primaryClass = {q-fin.CP}
}

@article{AndersenItkinKazbek2026,
  title = {Valuing {A}merican options and {F}lexible {F}orwards contracts in time-dependent models},
  author = {Andersen, L. and Itkin, A. and Kazbek, R.},
  year = {2026},
  eprint = {2606.27335},
  archivePrefix = {arXiv},
  primaryClass = {q-fin.CP}
}

@article{MoretNovati2004,
  author  = {Moret, Igor and Novati, Paolo},
  title   = {{RD}-Rational Approximations of the Matrix Exponential},
  journal = {BIT Numerical Mathematics},
  year    = {2004},
  volume  = {44},
  number  = {3},
  pages   = {595--615},
  month   = aug,
  doi     = {10.1023/B:BITN.0000046805.27551.3b}
}

@article{Linetsky2004,
  author = {Linetsky, V.},
  title = {Spectral expansions for {A}sian (average price) options},
  journal = {Operations Research},
  volume = {52},
  number = {6},
  pages = {856--867},
  year = {2004}
}

@article{CaiSongKou2015,
  author = {Cai, N. and Song, Y. and Kou, S.},
  title = {A general framework for pricing {A}sian options under {M}arkov processes},
  journal = {Operations Research},
  volume = {63},
  number = {3},
  pages = {540--554},
  year = {2015}
}

@article{RogersShi1995,
  author = {Rogers, L. C. G. and Shi, Z.},
  title = {The value of an {A}sian option},
  journal = {Journal of Applied Probability},
  volume = {32},
  number = {4},
  pages = {1077--1088},
  year = {1995}
}

@article{Vecer2001,
  author = {Ve{\v{c}}e{\v{r}}, J.},
  title = {A new {PDE} approach for pricing arithmetic average {A}sian options},
  journal = {Journal of Computational Finance},
  volume = {4},
  number = {4},
  pages = {105--113},
  year = {2001}
}

@article{Callaghan1997,
  author = {Callaghan, P. T.},
  title = {A simple matrix formalism for spin echo analysis of restricted diffusion under generalized gradient waveforms},
  journal = {Journal of Magnetic Resonance},
  volume = {129},
  number = {1},
  pages = {74--84},
  year = {1997}
}

@article{Grebenkov2007,
  author = {Grebenkov, D. S.},
  title = {{NMR} survey of reflected {B}rownian motion},
  journal = {Reviews of Modern Physics},
  volume = {79},
  number = {3},
  pages = {1077--1137},
  year = {2007}
}

@article{FangOosterlee2008,
  author = {Fang, F. and Oosterlee, C. W.},
  title = {A Novel Pricing Method for {E}uropean Options Based on {F}ourier-Cosine Series Expansions},
  journal = {SIAM Journal on Scientific Computing},
  volume = {31},
  number = {2},
  pages = {826--848},
  year = {2008}
}

@article{FangOosterlee2009,
  author = {Fang, F. and Oosterlee, C. W.},
  title = {Pricing early-exercise and discrete barrier options by {F}ourier-cosine series expansions},
  journal = {Numerische Mathematik},
  volume = {114},
  number = {1},
  pages = {27--62},
  year = {2009}
}

@article{AlMohyHigham2009,
  author = {Al-Mohy, A. H. and Higham, N. J.},
  title = {A new scaling and squaring algorithm for the matrix exponential},
  journal = {SIAM Journal on Matrix Analysis and Applications},
  volume = {31},
  number = {3},
  pages = {970--989},
  year = {2009}
}

@article{AbateValko2004,
  author = {Abate, J. and Valk{\'o}, P. P.},
  title = {Multi-precision {L}aplace transform inversion},
  journal = {International Journal for Numerical Methods in Engineering},
  volume = {60},
  number = {5},
  pages = {979--993},
  year = {2004}
}

@article{Talbot1979,
  author = {Talbot, A.},
  title = {The accurate numerical inversion of {L}aplace transforms},
  journal = {IMA Journal of Applied Mathematics},
  volume = {23},
  number = {1},
  pages = {97--120},
  year = {1979}
}

@article{Blanes2009,
  author = {Blanes, S. and Casas, F. and Oteo, J. A. and Ros, J.},
  title = {The {M}agnus expansion and some of its applications},
  journal = {Physics Reports},
  volume = {470},
  number = {5--6},
  pages = {151--238},
  year = {2009}
}

@article{Kac1949,
  author = {Kac, M.},
  title = {On distributions of certain {W}iener functionals},
  journal = {Transactions of the American Mathematical Society},
  volume = {65},
  number = {1},
  pages = {1--13},
  year = {1949}
}

@book{DLMF2010,
  author = {Olver, F. W. J. and Lozier, D. W. and Boisvert, R. F. and Clark, C. W.},
  title = {{NIST} Handbook of Mathematical Functions},
  publisher = {Cambridge University Press},
  address = {Cambridge},
  year = {2010}
}

@article{Zvan1998,
  author = {Zvan, R. and Forsyth, P. A. and Vetzal, K. R.},
  title = {Robust numerical methods for {PDE} models of {A}sian options},
  journal = {Journal of Computational Finance},
  volume = {1},
  number = {2},
  pages = {39--78},
  year = {1998}
}

@article{dHalluin2005,
  author = {d'Halluin, Y. and Forsyth, P. A. and Labahn, G.},
  title = {A semi-{L}agrangian approach for {A}merican {A}sian options under jump diffusion},
  journal = {SIAM Journal on Scientific Computing},
  volume = {27},
  number = {1},
  pages = {315--345},
  year = {2005}
}

@article{Strang1968,
  author = {Strang, G.},
  title = {On the construction and comparison of difference schemes},
  journal = {SIAM Journal on Numerical Analysis},
  volume = {5},
  number = {3},
  pages = {506--517},
  year = {1968}
}

@article{TurnbullWakeman1991,
  author = {Turnbull, S. M. and Wakeman, L. M.},
  title = {A quick algorithm for pricing {E}uropean average options},
  journal = {Journal of Financial and Quantitative Analysis},
  volume = {26},
  number = {3},
  pages = {377--389},
  year = {1991}
}

@article{Levy1992,
  author = {Levy, E.},
  title = {Pricing {E}uropean average rate currency options},
  journal = {Journal of International Money and Finance},
  volume = {11},
  number = {5},
  pages = {474--491},
  year = {1992}
}

@article{GemanYor1993,
  author = {Geman, H. and Yor, M.},
  title = {Bessel processes, {A}sian options, and perpetuities},
  journal = {Mathematical Finance},
  volume = {3},
  number = {4},
  pages = {349--375},
  year = {1993}
}

@article{Dufresne2000,
  author = {Dufresne, D.},
  title = {Laguerre series for {A}sian and other options},
  journal = {Mathematical Finance},
  volume = {10},
  number = {4},
  pages = {407--428},
  year = {2000}
}

@article{KemnaVorst1990,
  author = {Kemna, A. G. Z. and Vorst, A. C. F.},
  title = {A pricing method for options based on average asset values},
  journal = {Journal of Banking \& Finance},
  volume = {14},
  number = {1},
  pages = {113--129},
  year = {1990}
}

@article{CarverhillClewlow1990,
  author = {Carverhill, A. and Clewlow, L.},
  title = {Flexible convolution},
  journal = {Risk},
  volume = {3},
  number = {4},
  pages = {25--29},
  year = {1990}
}

@article{Benhamou2002,
  author = {Benhamou, E.},
  title = {Fast {F}ourier transform for discrete {A}sian options},
  journal = {Journal of Computational Finance},
  volume = {6},
  number = {1},
  pages = {49--68},
  year = {2002}
}

@article{FusaiMeucci2008,
  author = {Fusai, G. and Meucci, A.},
  title = {Pricing discretely monitored {A}sian options under {L}{\'e}vy processes},
  journal = {Journal of Banking \& Finance},
  volume = {32},
  number = {10},
  pages = {2076--2088},
  year = {2008}
}

@article{ZhangOosterlee2013,
  author = {Zhang, B. and Oosterlee, C. W.},
  title = {Efficient pricing of {E}uropean-style {A}sian options under exponential {L}{\'e}vy processes based on {F}ourier cosine expansions},
  journal = {SIAM Journal on Financial Mathematics},
  volume = {4},
  number = {1},
  pages = {399--426},
  year = {2013}
}

@article{ZhangOosterlee2014,
  author = {Zhang, B. and Oosterlee, C. W.},
  title = {Pricing of early-exercise {A}sian options under {L}{\'e}vy processes based on {F}ourier cosine expansions},
  journal = {Applied Numerical Mathematics},
  volume = {78},
  pages = {14--30},
  year = {2014}
}

@article{BarraquandPudet1996,
  author = {Barraquand, J. and Pudet, T.},
  title = {Pricing of {A}merican path-dependent contingent claims},
  journal = {Mathematical Finance},
  volume = {6},
  number = {1},
  pages = {17--51},
  year = {1996}
}

@article{BenAmeurBretonLEcuyer2002,
  author = {Ben-Ameur, H. and Breton, M. and L'Ecuyer, P.},
  title = {A dynamic programming procedure for pricing {A}merican-style {A}sian options},
  journal = {Management Science},
  volume = {48},
  number = {5},
  pages = {625--643},
  year = {2002}
}

@article{HansenJorgensen2000,
  author = {Hansen, A. T. and J{\o}rgensen, P. L.},
  title = {Analytical valuation of {A}merican-style {A}sian options},
  journal = {Management Science},
  volume = {46},
  number = {8},
  pages = {1116--1136},
  year = {2000}
}

@article{DaiKwok2006,
  author = {Dai, M. and Kwok, Y. K.},
  title = {Characterization of optimal stopping regions of {A}merican {A}sian and lookback options},
  journal = {Mathematical Finance},
  volume = {16},
  number = {1},
  pages = {63--82},
  year = {2006}
}

@article{LongstaffSchwartz2001,
  author = {Longstaff, F. A. and Schwartz, E. S.},
  title = {Valuing {A}merican options by simulation: a simple least-squares approach},
  journal = {Review of Financial Studies},
  volume = {14},
  number = {1},
  pages = {113--147},
  year = {2001}
}

@article{GeskeJohnson1984,
  author = {Geske, R. and Johnson, H. E.},
  title = {The {A}merican put option valued analytically},
  journal = {Journal of Finance},
  volume = {39},
  number = {5},
  pages = {1511--1524},
  year = {1984}
}

@article{Lord2008,
  author  = {Lord, Roger and Fang, Fang and Bervoets, Frank and Oosterlee, Cornelis W.},
  title   = {A fast and accurate {FFT}-based method for pricing early-exercise options under {L}\'evy processes},
  journal = {SIAM Journal on Scientific Computing},
  year    = {2008},
  volume  = {30},
  number  = {4},
  pages   = {1678--1705},
}

@Article{ItkinKitapbayev2024,
  author  = {A. Itkin and Y. Kitapbayev},
  journal = {Frontiers of mathematical finance},
  title   = {Semi-analytical pricing of options written on SOFR futures},
  year    = {2024},
  number  = {4},
  pages   = {520--559},
  volume  = {3},
}

@article{Itkin2026DSINC,
  title={DSINC beyond Heston: the 3/2 and other non-affine stochastic-volatility models},
  author={Itkin, Andrey},
  year={2026},
  eprint={2610.28847},
  archivePrefix={arXiv},
  primaryClass={q-fin.CP}
}

@article{ItkinDF2026,
  title={Diagonal Frog: High-order positivity-preserving FD schemes for anisotropic Fokker-Planck equations},
  author={Itkin, Andrey},
  year={2026},
  eprint={2606.23980},
  archivePrefix={arXiv},
  primaryClass={math.NA}
}

@article{Kirkby2016,
  author  = {Kirkby, J. Lars},
  title   = {An Efficient Transform Method for {A}sian Option Pricing},
  journal = {SIAM Journal on Financial Mathematics},
  volume  = {7},
  number  = {1},
  year    = {2016},
  doi     = {10.1137/16M1057127}
}

@article{CuiLeeLiu2018,
  author  = {Cui, Zhenyu and Lee, Chihoon and Liu, Yanchu},
  title   = {Single-transform formulas for pricing {A}sian options in a general approximation framework under {M}arkov processes},
  journal = {European Journal of Operational Research},
  volume  = {266},
  number  = {3},
  pages   = {1134--1139},
  year    = {2018}
}

@article{RuijterOosterlee2012,
  author  = {Ruijter, Marjon J. and Oosterlee, Cornelis W.},
  title   = {Two-dimensional {F}ourier cosine series expansion method for pricing financial options},
  journal = {SIAM Journal on Scientific Computing},
  volume  = {34},
  number  = {5},
  pages   = {B642--B671},
  year    = {2012},
  doi     = {10.1137/120862053}
}

@article{DingCuiYang2023,
  author  = {Ding, Kailin and Cui, Zhenyu and Yang, Xiaoguang},
  title   = {Pricing arithmetic {A}sian and {A}merasian options: A diffusion operator integral expansion approach},
  journal = {Journal of Futures Markets},
  volume  = {43},
  number  = {2},
  pages   = {217--241},
  year    = {2023},
  doi     = {10.1002/fut.22387}
}

@misc{LiuYangZhang2025,
  author       = {Liu, Yuhao and Yang, Nian and Zhang, Gongqiu},
  title        = {Pricing {A}merican {P}arisian Options under General Time-Inhomogeneous {M}arkov Models},
  year         = {2025},
  eprint       = {2503.11053},
  eprinttype   = {arXiv}
}

@book{KaratzasShreve1991,
  author    = {Karatzas, Ioannis and Shreve, Steven E.},
  title     = {Brownian Motion and Stochastic Calculus},
  edition   = {2},
  series    = {Graduate Texts in Mathematics},
  volume    = {113},
  publisher = {Springer},
  address   = {New York},
  year      = {1991}
}

@book{Pazy1983,
  author    = {Pazy, Amnon},
  title     = {Semigroups of Linear Operators and Applications to Partial Differential Equations},
  series    = {Applied Mathematical Sciences},
  volume    = {44},
  publisher = {Springer},
  address   = {New York},
  year      = {1983}
}

@article{Rannacher1984,
  author  = {Rannacher, Rolf},
  title   = {Finite element solution of diffusion problems with irregular data},
  journal = {Numerische Mathematik},
  volume  = {43},
  number  = {2},
  pages   = {309--327},
  year    = {1984}
}

@article{Lipton1999,
  author  = {Lipton, Alexander},
  title   = {Similarities via self-similarities},
  journal = {Risk},
  year    = {1999},
  volume  = {12},
  number  = {9},
  pages   = {101--105}
}

@Article{liptonSepp2011,
  author  = {A. Lipton and A. Sepp},
  title   = {Filling the gaps},
  pages   = {66-71},
  journal = {Risk Magazine},
  year    = {2011},
}

%%%%%%%%%%%%%%%%%%%%%%%%%%%%%%%%%%%%%%%%%%%%%%%%%%%%%%%%%%%%%%%%%%%%%%%%%%%%%
\appendix

\appendixpage
\numberwithin{equation}{section}
\setcounter{equation}{0}

\section{An Airy representation for one bucket} \label{sec:airy}

For one bucket the transform has an independent semi-analytical representation. It uses the resolvent and numerical Laplace inversion, not the direct Airy spectral decomposition of \cref{tab:spectralbasiscomparison}. Let $\hat{w}(\lambda, s) = \int_0^\infty e^{-\lambda \vartheta} w(\vartheta, s) \, d\vartheta$ be the Laplace transform in elapsed time $\vartheta$ of the bucket solution with terminal function $g$. On layer $i$ it solves
\begin{equation} \label{eq:laplace}
\frac{1}{2} \varsigma_i^2 \, \hat{w}'' + \left( \iu \xi (s - s_c) - \lambda \right) \hat{w} = -g,
\end{equation}
with $\hat{w}(\lambda, B_\pm) = 0$ and continuous values and slopes at the interfaces. The homogeneous solutions are Airy functions of $\alpha_i (s - s_c - y_\lambda)$, where $\alpha_i^3 = -2 \iu \xi / \varsigma_i^2$ and $y_\lambda = -\iu \lambda / \xi$, \cite{DLMF2010}. Let $\hat{w}_-$ and $\hat{w}_+$ be the homogeneous solutions that vanish at $B_-$ and $B_+$, propagated across the interfaces by matching values and slopes. Their Wronskian $\mathcal{W} = \hat{w}_- \hat{w}_+' - \hat{w}_-' \hat{w}_+$ is constant on $D$. With $\rho(s) = -2 g(s) / \varsigma^2(s)$,
\begin{equation} \label{eq:green}
\hat{w}(\lambda, S_*) = \frac{1}{\mathcal{W}} \left[ \hat{w}_+(S_*) \int_{B_-}^{S_*} \hat{w}_- \rho \, ds + \hat{w}_-(S_*) \int_{S_*}^{B_+} \hat{w}_+ \rho \, ds \right].
\end{equation}

The time-domain value follows from the fixed Talbot rule, \cite{Talbot1979,AbateValko2004}. That rule assumes a real time function and keeps a real part. Here $w$ is complex, so $\hat{w}(\bar{\lambda}) \ne \overline{\hat{w}(\lambda)}$, and the rule must be applied separately to $\frac{1}{2} \big( \hat{w}(\lambda) + \overline{\hat{w}(\bar{\lambda})} \big)$ and $\frac{1}{2 \iu} \big( \hat{w}(\lambda) - \overline{\hat{w}(\bar{\lambda})} \big)$, the transforms of the real and imaginary parts. In some sectors $\mathrm{Ai}$ and $\mathrm{Bi}$ grow together and their difference is lost. On each layer we therefore use the pair among $\mathrm{Ai}(z)$, $\mathrm{Bi}(z)$ and $\mathrm{Ai}(e^{\pm 2 \pi \iu / 3} z)$ with the best-conditioned Wronskian, and we compute in multiprecision arithmetic.

\section{Diagnostics of the cosine representation for closely spaced exercise dates} \label{sec:amres}

As noted in \cref{rem:spacing}, the finite spectral approximation need not preserve the ordering of the exact Bermudan values, which increase to the American value under the usual convergence conditions for optimal stopping. The Euclidean dissipation estimate in \cref{prop:dissipation} does not imply positivity of the reconstructed continuation operator.

The defect at the barriers at an exercise date can be seen directly for constant volatility. Fix $x$ and set $h_k(x) = (x / t_k - K_A)^+$. The continuation value tends to zero at an absorbing barrier, so the interior limits of $V_k(s, x)$ at both ends of $D$ equal $h_k(x)$. Killing fixes the value at a barrier to zero, but does not remove these interior limits when immediate exercise is available. For piecewise smooth exercise-date data, the unnormalized sine coefficients therefore satisfy
\begin{equation} \label{eq:exerciseboundarytail}
\frac{2}{L} \int_{B_-}^{B_+} V_k(s, x) \sin \left(\frac{n \pi (s - B_-)}{L}\right) ds
= \frac{2 h_k(x)}{n \pi} \left[1 - (-1)^n\right] + O(n^{-2}).
\end{equation}
The first term comes from the endpoint limits. Interior derivative jumps contribute to the remainder. Thus an explanation based only on an $n^{-2}$ tail from the exercise kink omits a slower contribution.

For the constant-volatility test, $\varsigma = 20$ and $L = 200$, so $\mu_n = \frac{1}{2} \varsigma^2 (n \pi / L)^2$. At $M = 64$, the diffusion damping factor $e^{-\mu_{M + 1} / N_{\mathrm{ex}}}$ is $2.85 \times 10^{-8}$, $1.69 \times 10^{-4}$, $1.30 \times 10^{-2}$ and $1.14 \times 10^{-1}$ for $12$, $24$, $48$ and $96$ dates, respectively. Increasing $M$ to $96$ reduces the 48-date factor to $6.29 \times 10^{-5}$. These factors describe diffusion smoothing. They are not error bounds for the coupled transform and exercise recursion.

We computed the Bermudan Call under constant volatility, with the barriers of the Bermudan test, for $12$, $24$, $48$ and $96$ equally spaced exercise dates, with the cosine representation \eqref{eq:bermrep} and without the cutoff $\zeta$. \Cref{tab:cosdiag} reports the values.

\begin{table}[!htb]
\centering
\caption{Bermudan at-the-money fixed-strike Call under constant volatility with barriers at 0 and 200, computed with the cosine representation \eqref{eq:bermrep} for equally spaced exercise dates.}
\label{tab:cosdiag}
\begin{tabular}{l
                S[table-format=2.0]
                S[table-format=1.6]
                S[table-format=2.1]}
\toprule
Method & {Exercise dates} & {Value} & {Time (s)} \\
\midrule
Spectral, $M = 64$, $F = 512$, $n_x = 2048$  & 12  & 5.139456 & 8.7  \\
Spectral, $M = 64$, $F = 512$, $n_x = 2048$  & 24  & 5.195976 & 16.6 \\
Spectral, $M = 64$, $F = 512$, $n_x = 2048$  & 48  & 5.222797 & 33.6 \\
Spectral, $M = 64$, $F = 512$, $n_x = 2048$  & 96  & 5.216501 & 60.0 \\
Spectral, $M = 64$, $F = 1024$, $n_x = 4096$ & 48  & 5.222396 & 78.1 \\
Spectral, $M = 96$, $F = 512$, $n_x = 2048$  & 48  & 5.228170 & 84.1 \\
\bottomrule
\end{tabular}
\end{table}

The spectral values decrease by $0.006296$ from $48$ to $96$ dates. This violates the ordering of the exact Bermudan values and implies that at least one of the two numerical errors has magnitude at least $0.003148$. At $48$ dates, doubling $F$ and $n_x$ changes the value by $-0.000401$, while increasing $M$ from $64$ to $96$ changes it by $0.005373$. The implementation also increases the price quadrature when $M$ increases. To separate these effects, we held $M = 64$ fixed and doubled the Gauss--Legendre order on every price panel from $8$ to $16$. The resulting prices are $5.222800$ and $5.216491$ for $48$ and $96$ dates, changes of only about $3 \times 10^{-6}$ and $10^{-5}$. These tests identify the price eigenfunction truncation as the principal source of error in these runs.

At $M = 96$, the 96-date price increases to $5.242963$, above the corresponding 48-date price $5.228170$. Increasing $M$ further to $128$ gives $5.245307$ for $96$ dates, with $F = 512$ and $n_x = 2048$ unchanged. For comparison, FD calculations with exactly $48$ exercise dates give $5.227106$ and $5.227793$ at $N_{\mathrm{FD}} = 400$ and $800$. With exactly $96$ dates they give $5.243714$ and $5.244544$. These comparisons separate the exercise schedule from the spatial and time-discretization errors. They confirm the substantial effect of increasing $M$, but do not establish convergence of the spectral prices at the finest reported accuracy. With exercise disabled, the 96-bucket spectral recursion at $M = 64$, $F = 512$ and $n_x = 2048$ gives $4.606571$. A single-bucket European calculation at $M = 192$ and $F = 256$ gives $4.606559$ for the same barriers. The difference of $1.2 \times 10^{-5}$ is much smaller than the discrepancy in the exercise calculation.

Values with such errors cannot be extrapolated in the number of exercise dates by \eqref{eq:richardson3}, which removes only errors with a regular expansion in the spacing of the dates.

Increasing $M$ restores the ordering but leaves a second error, in the running integral. To expose it, we ran the recursion with the cutoff $\zeta$ of \cref{sec:window} at $48$ dates, with $M = 96$, $F = 1024$ and $n_x = 4096$, and examined the value at $t = 0.5$. At a price $s$, let $\bar{x}^*(s)$ be the smallest average at which exercise is optimal. For prices from $30$ to $80$, $\bar{x}^*(s) - K_A = 0.024$, which corresponds to the first grid point above the strike line. The difference equals $0.27$ at $s = 90$, $1.05$ at $s = 95$, $5.9$ at $s = 100$ and $15.9$ at $s = 110$. For prices well below the strike the boundary therefore lies on the strike line, and the value has a kink in $x$ across it. At a fixed price, the cosine coefficients of the value decay like $n^{-2}$ and agree within about ten percent with those of the exercise value alone. At this date the damping factor of \cref{rem:spacing} equals $0.96$, $0.86$ and $0.54$ for the modes $n = 256$, $512$ and $1024$.

The truncated series oscillates near the kink. At $s = 40$ and $60$ the computed continuation value falls to $-2.2 \times 10^{-3}$ and $-2.1 \times 10^{-3}$ just above the strike line, although the exact value is positive. The maximum with the exercise value clips the downward oscillations at every date, so each increase of $F$ lowers the price. At $M = 96$ the increments for $F = 256$, $512$, $1024$ and $2048$, with $n_x = 4 F$, are $-1.35 \times 10^{-3}$, $-2.9 \times 10^{-4}$ and $-4.8 \times 10^{-5}$. The value at $F = 2048$ is $5.227769$ and took 311 seconds. At $F = 512$, raising $n_x$ from $2048$ to $8192$ changes the value by $1.4 \times 10^{-6}$. The error is therefore the truncation of the series, not the midpoint rule, and coefficients computed exactly on both sides of the boundary would not remove it. At $96$ dates, $M = 128$ and $F = 1024$ the recursion gives $5.244645$ after 621 seconds and has not converged in $F$.

Two variants preceded the window construction. In the first, the exercise value was propagated separately, using the unrestricted conditional Gaussian law of the increment under constant volatility multiplied by the survival probability, and only the remainder $\left( C_k - (x / t_k - K_A)^+ \right)^+$ was expanded. This factorization is approximate, because survival and the increment of the running integral are dependent. The experiment therefore tests this approximation as well as payoff separation. The remainder vanishes at the barriers, but it inherits the kink of the exercise value along the strike line in the continuation region, where the value itself is smooth. The results were worse at every $M$ and number of dates tested. With monthly exercise, $M = 64$ and $F = 512$, the error was $-6.9 \times 10^{-4}$, against $-6.7 \times 10^{-5}$ without separation. These results do not establish the performance of payoff separation with an accurate killed propagator.

In the second variant the exercise value was multiplied by the cutoff $\zeta$. At $M = 64$ and $F = 256$ the values then increase with the number of dates, $5.2283$, $5.2453$ and $5.2508$ for $48$, $96$ and $192$ dates, unlike the values $5.2237$, $5.2171$ and $5.2065$ without the cutoff.

\section{Comparison with damped-sinc inversion} \label{sec:dsincdisc}

We also implemented the damped-sinc (DSINC) inversion of \cite{AndersenItkinKazbek2026, Itkin2026DSINC}. It represents the law of the average in a local basis of damped sinc functions $e^{-\chi (x - x_j)} \operatorname{sinc}((x - x_j) / \Delta x)$, with a damping parameter $\chi$ and grid points $x_j$ spaced by $\Delta x$. In this representation the price reduces to a Parseval integral of the transform, evaluated at the complex frequencies $-\omega - \iu \chi$ for $\omega$ in a band, by Gauss--Legendre quadrature. For European claims the local basis therefore leaves no trace in the price, and DSINC and the cosine expansion are two quadratures of the same Parseval relation. With the exact Gaussian transform DSINC needed fewer evaluations than the cosine sum, 24 nodes for an error of $1.0 \times 10^{-10}$ and 32 nodes for $8.2 \times 10^{-13}$. With the spectral transform two effects reverse this ranking. For the centered average transform, the bound following \cref{prop:dissipation} permits an operator-norm growth factor of $e^{|\chi| L / 2}$. The implemented unbounded Call-payoff transform has a pole that approaches the integration contour as the damping decreases, which requires quadrature panels graded toward the origin. On the wide domain of \cref{sec:euro} DSINC then needed 70 nodes for the accuracy that the cosine sum reached with 49 to 97 terms. For double knock-out contracts the transform decays slowly and oscillates, and on $(60, 140)$ DSINC reached $1.1 \times 10^{-9}$ with 64 nodes, against $1.6 \times 10^{-10}$ for the cosine sum with 65 terms.

For Bermudan claims a local basis in the running integral might seem more natural, because the exercise decision creates a kink that a global cosine basis spreads over the whole interval. In our implementation it was not. The continuation value must be rebuilt on the whole reachable interval at every exercise date, and the frequency integral of DSINC must then resolve offsets as large as that interval, whatever the damping. The number of nodes becomes comparable to the number of cosine terms, while each node requires a propagation at a complex frequency. With $M = 48$ and 512 nodes per bucket, the DSINC error for the monthly Bermudan Call under constant volatility remained near $5 \times 10^{-3}$. The cosine version with $M = 48$ and 513 terms reached $5.7 \times 10^{-4}$, an accuracy limited by $M$. The advantage of DSINC in \cite{AndersenItkinKazbek2026} comes from an integral-equation formulation, in which the continuation value is needed only at the exercise boundary and the transition kernel over one time step is narrow. Backward induction over the full interval of the running integral offers neither property.

The window construction of \cref{sec:window} obtains locality in the running integral with cosines. A damped-sinc basis could replace the cosines on the window, but we do not expect a gain. The window is bounded, and the series \eqref{eq:windowcont} converges through the decay of the propagators, so no damping is needed. Both bases are limited by the same bandwidth, set by the variance of the increment given the prices at both ends of the bucket, and therefore need about the same number of transform evaluations. The uniform frequencies \eqref{eq:windowfreq} also permit fast Fourier transforms along the grid and over the boundary cells, which a Gauss--Legendre set of frequencies would not.

The window is shared by all prices, however, and its length $L \Delta t$ is set by the barriers. For a given initial price, the kernel occupies an interval of width of order $\varsigma \Delta t^{3/2}$ within it. A representation local in price as well as in the increment could exploit this, with a number of frequencies that does not grow as the dates come closer. The damped-sinc results above concern the backward induction over the whole reachable interval. We have not tested a damped-sinc version of the window construction or such a local representation.

These comparisons concern the damping choices, frequency quadrature and global reconstruction used in our implementation. They do not establish that damped-sinc inversion is inferior for every implementation or for an integral-equation formulation of the Asian exercise problem.

\end{document}